\documentclass[pra,a4paper, amsfonts, amssymb, amsmath, reprint, showkeys, nofootinbib, twoside,superscriptaddress]{revtex4-1}
\usepackage[english]{babel}
\usepackage[utf8]{inputenc}
\usepackage{graphicx}
\usepackage[left=23mm,right=13mm,top=35mm,columnsep=15pt]{geometry}
\usepackage[T1]{fontenc}

\usepackage[pdftex, pdftitle={Polaritonic Metasurfaces From Two-Dimensional Semiconductors}, pdfauthor={Hiram E. Díaz Berríos, Oriol Rubies-Bigorda, Valentin Walther}]{hyperref}
\newcommand{\SMref}[2]{SM, Sec.~S#1, ``#2''}

\begin{document}

\title{Polaritonic Metasurfaces From Two-Dimensional Semiconductors}

\author{Hiram E. Díaz Berríos}
\affiliation{Elmore Family School of Electrical and Computer Engineering, Purdue University, West Lafayette, Indiana 47907, USA}

\author{Oriol Rubies-Bigorda}
\affiliation{Department of Physics, Massachusetts Institute of Technology, Cambridge, Massachusetts 02139, USA}
\affiliation{Department of Physics, Harvard University, Cambridge, Massachusetts 02138, USA}

\author{Valentin Walther}
\email{vwalther@purdue.edu}
\affiliation{Department of Chemistry, Purdue University, West Lafayette, Indiana 47907, USA}
\affiliation{Department of Physics and Astronomy, Purdue University, West Lafayette, Indiana 47907, USA}

\date{\today}

\begin{abstract}
We develop a light scattering theory for polaritonic metasurfaces formed by spatially patterned two-dimensional excitonic materials. The theory connects the familiar limits of homogeneous monolayered semiconductors and localized-emitter arrays, as realized by atomic lattices, revealing an intermediate regime whose optical response is determined by collective light-matter interactions, excitonic motion, and confinement. We identify pronounced interference structures and polarization-dependent optical responses that can be traced back to a Fano interference of bright and dark states, connected by modulation-induced scattering. In addition, distinct states within the light-cone are shown to be symmetry-protected from scattering and to form long-lived states with large Purcell enhancement. Together, these results establish patterning as an attractive design handle on the collective optical response of polaritonic metasurfaces, giving access to a wide array of flexible optical bandstructures beyond the limits of point-like emitters and broad-band semiconductors.
\end{abstract}

\maketitle

\section{Introduction}
\label{sec:Introduction}
The collective interaction of light with ensembles of emitters is a foundational principle in optics appearing across a wide range of physical systems. These span from biological settings, where coherent excitation dynamics has been observed in the energy transport of photosynthetic complexes~\cite{Engel2007}, to artificial solid-state platforms such as semiconductor quantum dots~\cite{Scheibner2007} and organic molecules~\cite{Lange2024}, where collective radiative behavior can be directly explored. The principle is that emitters exchange radiation through a common electromagnetic environment, so that the response of each constituent depends on the field generated by the others. The same electromagnetic coupling gives rise to both coherent collective frequency shifts and collective radiative decay, while the spatial arrangement of the emitters determines how the resulting collective modes couple to the available radiation channels.

Controlled collective optical responses therefore require not only that the emitters are spectrally similar, but also that the relative phases between them can be carefully engineered, so that pronounced interference effects can occur. Spatially ordered arrays of laser-trapped and -cooled atoms at separations comparable to the emitters' wavelength have consequently become a leading platform for controlling collective optical response, combining well-resolved narrow optical transitions with near-perfect positional control in the ultracold regime. Such systems have enabled the observation and manipulation of collective linear effects including cooperative frequency shifts and enhanced reflection~\cite{Bettles2016,Shahmoon2017,AsenjoGarcia2017PRX,Rui2020}, while more recent work has explored many-excitation cooperative emission and Dicke superradiance~\cite{Douglas_2026,Masson2022,Robicheaux2021,Rubies2023}, engineered coupling to subradiant optical modes~\cite{Rubies_2022,Ruostekoski_2022,Rusconi_2021}, and nonlinear photon--photon interactions in Rydberg-dressed arrays~\cite{Zhang2022,DarrickPRL,Srakaew2023}.

A complementary avenue toward collective optical control is provided by solid-state systems, with the immediate advantages of direct integration into nanophotonic structures and access to subwavelength spatial structuring. The major drawback, however, is that spatial and spectral disorder can strongly obscure collective effects through the loss of control over the relative phases and resonance frequencies of the emitters. For example, in randomly distributed resonant ensembles, strong near-field interactions between closely spaced emitters can substantially renormalize the collective resonance spectrum and limit the attainable coherent optical response~\cite{Andreoli2021}. Conventional dielectric metasurfaces circumvent the need for spectral matching of microscopic emitters by exploiting materials with a strong dielectric response and low optical losses over a broad spectral range, while recovering spatial control through ordered arrays of subwavelength structures~\cite{YuCapasso2014}. In such systems, narrow optical resonances can be engineered through the geometry of the dielectric structures rather than relying on an intrinsically narrow material transition.

An alternative route is to utilize excitonic materials that support bright, narrow-band optical resonances while retaining the possibility of integrated subwavelength spatial structuring. One prominent example are excitons within atomically thin transition-metal dichalcogenides (TMDs), which support exceptionally bright transitions with narrow homogeneous linewidths~\cite{Wang2018RMP,Moody2015,Cadiz2017}. Their two-dimensional geometry relaxes the kinematic constraints of bulk light scattering, since only the in-plane momentum must be conserved, leaving a finite region of exciton momenta that can radiate into free-space photons. This coupling between excitons and the electromagnetic field gives the optical response a naturally polaritonic character, with experimentally accessible consequences including near-perfect reflection~\cite{Back2018,Scuri2018} and strong controllable optical nonlinearities~\cite{Walther2022,Wild2018}. At the same time, the excitonic energy landscape can itself be spatially structured through material patterning, dielectric environments, and electrostatic confinement~\cite{Thureja2022,TorresLopez2026,KunduDaJornada2026}. Recent work on patterned van der Waals systems and metasurface--semiconductor hybrids has further demonstrated the potential for engineering exciton--photon bands, bound states in the continuum, and geometry-dependent topology~\cite{Berhe2026,HeimigReview2026,Shen2026,HeimigFlatbands2026,Pantiukhina2026,Zanotti2026}. We refer to spatially structured excitonic materials in which external structuring determines the polaritonic mode structure as as \emph{polaritonic metasurfaces}.

In this work, we develop a general light scattering framework for polaritonic metasurfaces formed from spatially structured two-dimensional semiconductors (Sec.~\ref{sec:System_Method}). Our framework explicitly considers the motional degree of freedom of the excitons and accounts for the coherent and dissipative coupling mediated by the electromagnetic field, recovering the collective response of a homogeneous excitonic sheet and the discrete dipole--dipole interactions of a localized-emitter array in the respective limits (Sec.~\ref{sec:Hom_to_Dipole}). We then examine the interference between the resulting collective modes and analyze their signatures in the reflection spectrum, both in the ideal coherent limit and in the presence of homogeneous broadening (Sec.~\ref{sec:Fano}). We next answer how the material parameters and spatial structure of the system control these collective interactions and the resulting multimode response (Sec.~\ref{sec:KE_Reshapes_Spectrum}). Finally, we show how the collective modes can be accessed locally through strong near-field Purcell enhancement of a nearby dipole emitter (Sec.~\ref{sec:Purcell}).
\begin{figure}[tp]
    \centering
    \includegraphics[width=1\linewidth]{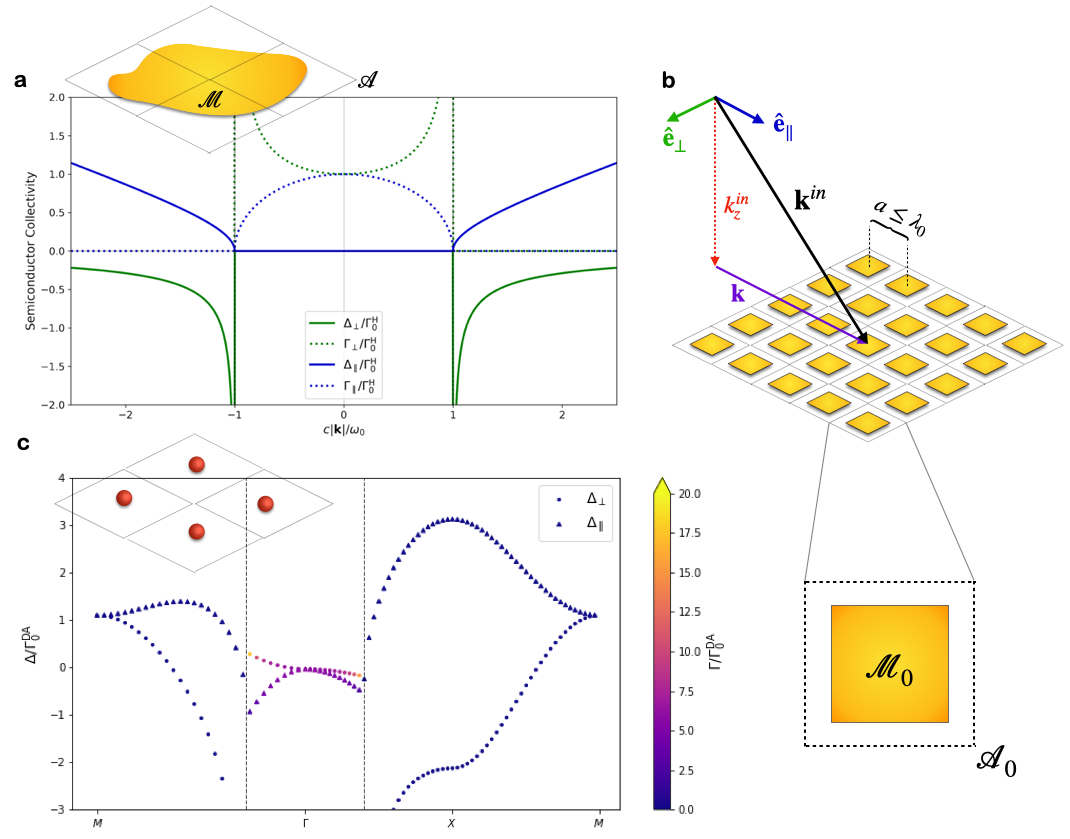}
    \caption{\textbf{Collective Optical Response of Two-Dimensional Meta-surfaces.} \textbf{(a)} Homogeneous two-dimensional excitonic sheet with continuous material support $\mathcal M\subset\mathcal A$. The corresponding coherent shifts $\Delta_{\perp,\parallel}$ (solid) and collective decay rates $\Gamma_{\perp,\parallel}$ (dotted) are shown as a function of the normalized in-plane momentum $c|\mathbf k|/\omega_0$, with the free-space light-cone boundaries indicated by vertical dotted lines. \textbf{(b)} Example of a periodically structured excitonic sheet considered in this work. Identical material regions $\mathcal M_0$ are arranged on a subwavelength square lattice of spacing $a<\lambda_0$ and contained within unit cells $\mathcal A_0$. An incident plane wave with in-plane Bloch momentum $\mathbf k$ and polarization basis $\{\hat{\mathbf e}_\perp,\hat{\mathbf e}_\parallel\}$ couples to the collective excitonic response. Spatial confinement within each material region allows to interpolate between the homogeneous-sheet and localized-emitter limits. \textbf{(c)} Discrete atomic-array obtained when each material region is reduced to a localized optical degree of freedom. Collective shifts along the $M$--$\Gamma$--$X$--$M$ path are shown for the two polarization branches, with the corresponding collective linewidth encoded by color.}
    \label{fig:concept_overview}
\end{figure}
\section{System and Theoretical Framework}
\label{sec:System_Method}

We begin by considering a two-dimensional semiconducting material with an excitonic resonance, embedded in vacuum in the $\mathrm{z}=0$ plane.  The in-plane coordinate domain is denoted by $\mathcal A=\mathbb R^2$, while $\mathcal{M}\subseteq\mathcal A$ denotes the spatial extent on which an exciton can be excited within $\mathcal{A}$; $\mathcal{M}$ is thus understood as the total material support [Fig.~\ref{fig:concept_overview}(a)].

We consider optical fields which are near-resonant with a single electronic exciton transition $\omega_0 = 2\pi c/\lambda_0$. Furthermore, we assume the excitonic susceptibility to be isotropic within the plane and zero orthogonal to the plane, and describe the exciton field $\hat{\mathbf f}(\boldsymbol{\rho})$ as bosonic, with in-plane Cartesian components $\alpha,\beta\in\{\mathrm{x},\mathrm{y}\}$ satisfying
\begin{equation}
    \left[
    \hat{\mathrm{f}}_\alpha(\boldsymbol{\rho}),
    \hat{\mathrm{f}}_\beta^\dagger(\boldsymbol{\rho}')
    \right]
    =
    \delta_{\alpha\beta}
    \delta(\boldsymbol{\rho}-\boldsymbol{\rho}').
\end{equation}
The corresponding polarization density of the system can then be written as
\begin{subequations}
    \begin{align}
        \hat{\mathbf P}(\boldsymbol{\rho},z)
        &=
        \hat{\mathbf P}^{2D}(\boldsymbol{\rho})\,\delta(z),
        \\
        \hat{\mathbf P}^{2D}(\boldsymbol{\rho})
        &=
        \sqrt{\mathcal F_0}\,
        \mathcal D(\boldsymbol{\rho})
        \hat{\mathbf f}(\boldsymbol{\rho}),
    \end{align}
\end{subequations}
where $\mathcal F_0$ sets the oscillator-strength of the homogeneous material~\cite{Hopfield1958,Ivchenko2005} with units $[\mathrm{C}^2]$, and $\mathcal D(\boldsymbol{\rho})$ is a dimensionless optical-activity profile defined on $\mathcal M$ such that the corresponding oscillator-strength density is given as $\mathcal F(\boldsymbol{\rho}) = \mathcal F_0 |\mathcal D(\boldsymbol{\rho})|^2$.  Unless stated otherwise, $\mathcal D$ is understood to vanish outside $\mathcal M$, allowing the polarization integrals below to be written over the full in-plane domain.

In frequency units, $\hat{\mathcal H}=\hat H/\hbar$, the resulting effective Hamiltonian is then given as
\begin{equation}
    \hat{\mathcal H}^{\mathrm{eff}}
    =
    \hat{\mathcal H}_X
    +
    \hat{\mathcal H}_{\mathrm{coll}}
    +
    \hat{\mathcal H}_{\mathrm{probe}}.
    \label{eq:General_Material_Support_Hamiltonian}
\end{equation}
Using $\omega_0$ as our reference frequency, the bare matter dynamics are governed by the exciton's kinetic energy and a spatially dependent potential profile $\varpi(\boldsymbol{\rho})$ given as,
\begin{equation}
    \begin{aligned}
        \hat{\mathcal H}_X
        ={}&
        \int_{\mathcal A}
        d^2\boldsymbol{\rho}\;
        \hat{\mathbf f}^{\dagger}(\boldsymbol{\rho})
        \left[
        -\frac{\hbar}{2M_X}
        \nabla_{\boldsymbol{\rho}}^2
        +
        \varpi(\boldsymbol{\rho})
        \right]
        \hat{\mathbf f}(\boldsymbol{\rho}),
    \end{aligned}
    \label{eq:General_Matter_Hamiltonian}
\end{equation}
where $M_X$ is the exciton's mass, and $\varpi(\boldsymbol{\rho})$ is a local potential which can describe spatial detuning, or other single particle potential profiles~\cite{Yu2017moire,Seyler2019,Tran2019}. Treating the exciton as a point particle rather than explicitly as an electron-hole pair is appropriate as long as the exciton's size is much smaller than the natural length-scale associated with the potential profile $\varpi(\boldsymbol{\rho})$~\cite{Savona2007,Brem2020Moire}.  The electromagnetic environment generates coherent and dissipative dipole-dipole interactions between the excitonic polarizations such that,
\begin{equation}
    \begin{aligned}
        \hat{\mathcal H}_{\mathrm{coll}}
        &={}
        -\Gamma_0^{\mathrm H}\mathrm{k}_0
        \int_{\mathcal A}
        d^2\boldsymbol{\rho}
        \int_{\mathcal A}
        d^2\boldsymbol{\rho}'\,
        \mathcal D^*(\boldsymbol{\rho})\mathcal D(\boldsymbol{\rho}')
        \\
        &\times
        \hat{\mathbf f}^{\dagger}(\boldsymbol{\rho})
        \cdot
        \bar{\mathbf G}
        (\boldsymbol{\rho}-\boldsymbol{\rho}',\mathrm{z} = \mathrm{z}' = 0;\omega_0)
        \cdot
        \hat{\mathbf f}(\boldsymbol{\rho}'),
    \end{aligned}
    \label{eq:General_Collective_Hamiltonian}
\end{equation}
where $\bar{\mathbf G}$ is the free-space dyadic Green tensor evaluated at $\omega_0$~\cite{AsenjoGarcia2017PRX, NovotnyHecht2012,WylieSipe1984} (see \SMref{1}{Electromagnetic Green Tensor Representation}) and $\Gamma_0^{\mathrm H} = \mathcal{F}_0 \mathrm{k}_0/\varepsilon_0\hbar$ fixes the radiative interaction scale of the system. This frequency-independent formulation of the light-mediated collective interactions rests on the Born--Markov approximation, and is well satisfied for optical exciton transitions~\cite{Lehmberg1970,AsenjoGarcia2017PRA}. Throughout the text we will adopt the convention $\bar{\boldsymbol{\Delta}}^{\mathrm H} -i\bar{\boldsymbol{\Gamma}}^{\mathrm H}/2 = -\Gamma_0^{\mathrm H}\mathrm{k}_0\bar{\mathbf G}(\mathrm{z} = \mathrm{z}' = 0; \omega_0)$, where upper-script $\mathrm{H}$ is used to denote the collective interactions of the homogeneous excitonic material sheet~\cite{Andreani1991,Wild2018,Wild2020Thesis}. Under the rotating wave approximation, the incident optical field couples to the excitons through
\begin{equation}
    \begin{aligned}
        \hat{\mathcal H}_{\mathrm{probe}}
        ={}&
        -\frac{\sqrt{\mathcal F_0}}{\hbar}
        \int_{\mathcal A}
        d^2\boldsymbol{\rho}\,
        \Big[
        \mathcal D^*(\boldsymbol{\rho})
        \hat{\mathbf f}^{\dagger}(\boldsymbol{\rho})\cdot
        \hat{\mathbf E}^{+}_0(\boldsymbol{\rho})
        \\
        &\hspace{4.5cm}
        +
        \mathrm{H.c.}
        \Big],
    \end{aligned}
    \label{eq:General_Probe_Hamiltonian}
\end{equation}
These Hamiltonians illustrate that there are three physically distinct routes for spatially modulating the excitonic response. First, the material support $\mathcal M$ specifies where the excitons can exist. Second, $\varpi(\boldsymbol{\rho})$ in unison with the excitonic mass $M_X$ modifies the local bare matter energy sector and sets the corresponding kinetic energy scale. Third, $\mathcal D(\boldsymbol{\rho})$ controls the local optical activity. These operations need not be physically equivalent: modifying $\mathcal D$ can redistribute the oscillator strength without confining the motion, while a sufficiently large spatial modulation of $\varpi$ can directly reshape the motional eigenstates. Monolayer TMDs provide several experimentally established routes for realizing such spatial control. For example, exciton energies and binding energies can be modified through electrostatic carrier control and external dielectric screening~\cite{Ross2013,Chernikov2015,Raja2017}. Spatial dielectric patterning has likewise been used to engineer the excitonic energy landscape~\cite{Utama2019,Forsythe2018,Xu2021}, and recent proposals show that periodic electrostatic potentials can act directly on the exciton's motion through the quadratic Stark response~\cite{Thureja2022,Thureja2024,Heithoff2024,TorresLopez2026}. Each of these experimental modulation routes can thus be traced back to one of the generic profiles considered above to reflect its effects on the system. Going forward, we formulate the theory in terms of the generic profiles $\mathcal M$, $\varpi(\boldsymbol{\rho})$, $M_X$ and $\mathcal D(\boldsymbol{\rho})$, making predictions applicable to all structuring mechanisms.

\subsection{Modulation and the Motional Basis}
\begin{figure*}[t]
    \centering
    \includegraphics[width=1\linewidth]{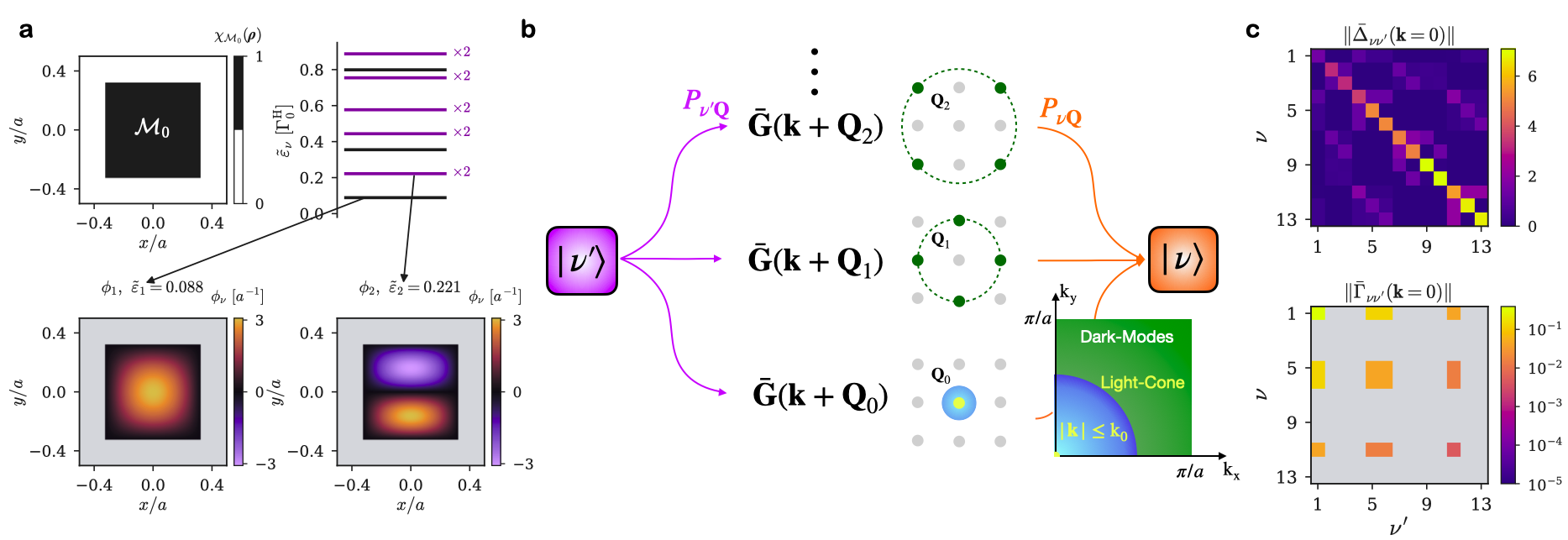}
    \caption{ \textbf{Mechanism of Light Mediated Collective Interactions Between Motional States.} (a) A strongly modulated square material region of width $w/a = 0.65$ within a unit cell supports a discrete energetic ladder of exciton center-of-mass (COM) eigen-states (i.e. motional states) $\phi_{\nu}(\boldsymbol{\rho})$ with energies $\widetilde{\epsilon}_{\nu}$. (b) Mechanism by which a motional state $\nu'$ couples to the electromagnetic field with amplitude $P_{\nu'\mathbf Q}(\mathbf{k})$ in each reciprocal sector $\mathbf{k}+\mathbf Q$, propagates through $\bar{\mathbf G}(\mathbf{k}+\mathbf Q)$, and re-couples to motional state $\nu$ with amplitude $P_{\nu\mathbf Q}^{*}(\mathbf{k})$.  The reciprocal sector, $\mathbf Q_0=0$, lies inside the light cone and provides the far-field radiative channels (inset), whereas higher order diffraction shells $\mathbf Q_{1},\mathbf Q_{2},\ldots$ lie outside the light cone in the sub-wavelength regime and mediate evanescent coherent interactions. (c) Norms of the projected coherent $\bar{\boldsymbol{\Delta}}_{\nu\nu'}$ and radiative $\bar{\boldsymbol{\Gamma}}_{\nu\nu'}$ coupling matrix elements connecting a broad set of motional states at normal incidence, for square patches at inter-patch distance $a/\lambda_0 = 1/5$, and exciton mass $M_X/m_0 = 1$ where $m_0$ is the electron's rest mass. Grey color in contours (a,c) are equivalently zero for their respective plotting observable.}
    \label{fig:reciprocal_mechanism}
\end{figure*}
We consider a periodic arrangement of identical material regions $\mathcal M_j=\boldsymbol\rho_j+\mathcal M_0$ on a square lattice with lattice spacing $a$ in the sub-wavelength regime, as shown in Fig.~\ref{fig:concept_overview}(b)~\cite{Bettles2016,Shahmoon2017,AsenjoGarcia2017PRX,Perczel2017PRA}. Each material region is contained within a unit cell $\mathcal A_j$ of area $A_0=a^2$, centered at the lattice position $\boldsymbol\rho_j$, such that $\mathcal M_j=\mathcal M\cap\mathcal A_j$. The motional eigenstates within each unit cell are governed by the bare matter Hamiltonian, Eq.~\eqref{eq:General_Matter_Hamiltonian}, and satisfy the time-independent Schr\"odinger equation,
\begin{equation}
    \left[
    -\frac{\hbar}{2M_X}
    \nabla_{\boldsymbol{\rho}}^2
    +
    \varpi_j(\boldsymbol{\rho})
    \right]
    \phi_{j\nu}(\boldsymbol{\rho})
    =
    \Tilde{\epsilon}_{j\nu}\phi_{j\nu}(\boldsymbol{\rho}).
    \label{eq:Etched_COM_Eigenproblem_Main}
\end{equation}
This type of spatial modulation can be imposed by removing material~\cite{Wei2017,Munkhbat2020,Danielsen2021,vandeGroep2020}, or dynamically through a local confining potential outside the target excitonic region $\mathcal M_j$ on a homogeneous sheet. As this potential becomes large, the eigenfunctions vanish outside $\mathcal M_j$ and a system of disconnected material regions, $\phi_{j\nu}|_{\partial\mathcal M_j}=0$, is recovered. The eigenfunctions $\{\phi_{j\nu}\}$ then form a discrete orthonormal basis of the motional states [Fig.~\ref{fig:reciprocal_mechanism}(a)], analogous to the Wannier states of tightly confined optical lattices. All calculations of lattices of finite modulation depth based on the motional-state basis are verified against computations using a global basis to exclude effects of finite wave function overlap between adjacent sites. The corresponding excitonic field may therefore be expanded in its motional-state basis as
\begin{equation}
    \hat{\mathrm f}_{j\alpha}(\boldsymbol{\rho})
    =
    \sum_{\nu}
    \phi_{j\nu}(\boldsymbol{\rho})
    \hat{\mathrm b}_{j\nu\alpha},
    \label{eq:Confined_COM_Expansion_Main}
\end{equation}
where $\hat{\mathrm b}_{j\nu\alpha}$ annihilates an exciton in $\mathcal M_j$ in the motional mode $\nu$ with in-plane polarization $\alpha$. Due to the periodicity of the material arrangement, the local motional eigenfunctions and their corresponding energies are identical up to lattice translations, such that $\phi_{j\nu}(\boldsymbol\rho) =\phi_\nu(\boldsymbol\rho-\boldsymbol\rho_j)$ and $\Tilde{\epsilon}_{j\nu}=\Tilde{\epsilon}_{\nu}$.

For an array containing $N$ unit cells, the motional operators introduced in Eq.~\eqref{eq:Confined_COM_Expansion_Main} are transformed to the Bloch basis as
\begin{equation}
    \hat{\mathrm b}_{\nu\alpha}(\mathbf{k})
    =
    \frac{1}{\sqrt{N}}
    \sum_j
    e^{-i\mathbf{k}\cdot\boldsymbol{\rho}_j}
    \hat{\mathrm b}_{j\nu\alpha},
    \label{eq:COM_Bloch_Operator}
\end{equation}
where $\mathbf{k}$ lies in the first Brillouin zone, $\mathcal K=[-\pi/a,\pi/a)^{\times2}$.

The coupling of each motional mode to a reciprocal electromagnetic sector is determined by the optical form factor
\begin{equation}
    \begin{aligned}
        P_{\nu\mathbf Q}(\mathbf{k})
        ={}&
        \frac{1}{\sqrt{A_0}}
        \int_{\mathcal M_0}
        d^2\boldsymbol{\rho}\;
        \mathcal D(\boldsymbol{\rho})
        \phi_\nu(\boldsymbol{\rho})
        e^{-i(\mathbf{k}+\mathbf Q)\cdot\boldsymbol{\rho}},
    \end{aligned}
    \label{eq:Optical_Form_Factor_Main}
\end{equation}
where $\mathbf Q=(2\pi/a)(\mathrm q_x,\mathrm q_y)$, with $\mathrm q_x,\mathrm q_y\in\mathbb Z$, denotes a reciprocal-lattice vector~\cite{AsenjoGarcia2017PRX,Perczel2017PRA,GarciaDeAbajo2007}. Each $\mathbf Q$ labels an electromagnetic momentum sector $\mathbf k+\mathbf Q$, or equivalently a Bragg diffraction order, with $\mathbf Q=0$ denoting the zeroth order.

Eq.~\eqref{eq:Optical_Form_Factor_Main} resolves how a given motional state distributes its optical amplitude among the diffraction orders, or how a material excitation is addressed by a given diffraction order. Since the electromagnetic field couples to the material only through the optical activity profile $\mathcal D$, the corresponding material excitation profiles are the windowed plane waves $\Phi_{\mathbf Q}(\boldsymbol\rho;\mathbf k) =\mathcal D^*(\boldsymbol\rho) e^{i(\mathbf k+\mathbf Q)\cdot\boldsymbol\rho}/\sqrt{A_0}$ on $\mathcal M_0$. The optical form factor then represents the overlap $P_{\nu\mathbf Q}(\mathbf k) =\langle\Phi_{\mathbf Q}(\mathbf k)|\phi_\nu\rangle$. Using the completeness of the motional eigenfunctions, we obtain
\begin{equation}
    \sum_{\nu}
    \left|
    P_{\nu\mathbf Q}(\mathbf{k})
    \right|^2
    =
    \frac{1}{A_0}
    \int_{\mathcal M_0}
    d^2\boldsymbol{\rho}\,
    |\mathcal D(\boldsymbol{\rho})|^2
    =
    s ,
    \label{eq:Form_Factor_Completeness_Main}
\end{equation}
independently of both $\mathbf{k}$ and $\mathbf Q$, where $s$ is the dimensionless optical weight of the material region relative to the unit cell. Thus, all diffraction orders address material excitation profiles of equal norm, $\langle\Phi_{\mathbf Q}|\Phi_{\mathbf Q}\rangle=s$. These profiles, however, need not be mutually orthogonal, their overlap $\langle\Phi_{\mathbf Q}|\Phi_{\mathbf Q'}\rangle =A_0^{-1}\int_{\mathcal M_0}|\mathcal D|^2 e^{i(\mathbf Q'-\mathbf Q)\cdot\boldsymbol\rho} \,d^2\boldsymbol\rho$ is determined by the Fourier components of the oscillator-strength profile. Consequently, even though a material excitation may be addressed through a single electromagnetic diffraction order, its polarization need not be confined to that order.

Projecting $\hat{\mathcal H}^{\mathrm{eff}}$ without the probe Hamiltonian (i.e. $\hat{\mathcal H}_{\mathrm{probe}} = 0$) onto the motional states basis gives
\begin{equation}
    \begin{aligned}
        \bar{\boldsymbol{\mathcal H}}^{\mathrm{eff}}_{\nu\nu'}(\mathbf{k})
        ={}&
        \widetilde{\epsilon}_{\nu}
        \delta_{\nu\nu'}\mathbb I_2
        +
        \bar{\boldsymbol{\Delta}}_{\nu\nu'}(\mathbf{k})
        -
        \frac{i}{2}
        \bar{\boldsymbol{\Gamma}}_{\nu\nu'}(\mathbf{k}),
    \end{aligned}
    \label{eq:Projected_Hamiltonian_Main}
\end{equation}
where $\mathbb I_2$ acts in the two-dimensional in-plane polarization space, and the collective light-mediated interactions acquire the form,
\begin{equation}
    \begin{aligned}
        &\bar{\boldsymbol{\Delta}}_{\nu\nu'}(\mathbf{k})
        -\frac{i}{2}
        \bar{\boldsymbol{\Gamma}}_{\nu\nu'}(\mathbf{k})
        \\
        &\qquad =
        -\Gamma_0^{\mathrm H}\mathrm{k}_0
        \sum_{\mathbf Q}
        P_{\nu\mathbf Q}^{*}(\mathbf{k})
        \bar{\mathbf G}(\mathbf{k}+\mathbf Q;\omega_0)
        P_{\nu'\mathbf Q}(\mathbf{k})
    \end{aligned}
    \label{eq:Projected_Self_Energy_Main}
\end{equation}
as derived in \SMref{2}{Collective Hamiltonian in Motional Basis}. Equation~\eqref{eq:Projected_Self_Energy_Main} highlights the mechanism  how the periodic structure couples different motional states [Fig.~\ref{fig:reciprocal_mechanism}(b)]. A mode $\nu'$ first couples to the electromagnetic field with momentum $\mathbf{k}+\mathbf Q$ and amplitude $P_{\nu'\mathbf Q}(\mathbf{k})$.  The corresponding field is then propagated according to the electromagnetic Greens function which recouples into another motional mode $\nu$ with amplitude $P_{\nu\mathbf Q}^{*}(\mathbf{k})$. The interference between the different motional states across the diffraction orders $\mathbf Q$ therefore generates non-perturbative collective shifts and off-diagonal couplings between such motional states as seen in Fig.~\ref{fig:reciprocal_mechanism}(c).

\subsection{Zeroth-Order Bragg Doorway and Diffractive Manifold}
\label{sec:Radiative_Budget}

Since the lattice is subwavelength, only the zeroth order, $\mathbf Q=0$, overlaps with the free-space light cone $|\mathbf{k}| < \mathrm{k}_0$, and hence contains the non-vanishing decay operator $\bar{\boldsymbol{\Gamma}}$; all other $\mathbf Q\neq0$ diffraction orders remain evanescent. The decay operator is therefore built from the windowed plane wave $\Phi_0$, and by expressing the homogeneous-sheet decay tensor $\bar{\boldsymbol{\Gamma}}^{\mathrm{H}}$ in its natural polarization basis $\sigma\in\{\perp,\parallel\}$ given in \SMref{3}{Collective Response of a Homogeneous Excitonic Sheet} we get,
\begin{subequations}
    \begin{align}
        &\bar{\boldsymbol{\Gamma}}(\mathbf k)
        =
        s\sum_{\sigma}
        \Gamma_{\sigma}^{\mathrm H}(\mathbf k)
        |\mathrm B_{\sigma}(\mathbf k)\rangle
        \langle\mathrm B_{\sigma}(\mathbf k)|,
        \label{eq:Radiative_Decay_Matrix}
        \\
        &|\mathrm B_{\sigma}(\mathbf k)\rangle
        =
        \frac{1}{\sqrt{s}}
        |\Phi_0(\mathbf k)\rangle
        \otimes\mathbf e_\sigma(\mathbf k),
        \label{eq:Bragg_Doorway_Radiative_Vector}
    \end{align}
\end{subequations}
where $\langle\mathrm B_{\sigma}(\mathbf{k})|\mathrm B_{\sigma'}(\mathbf{k})\rangle = \delta_{\sigma\sigma'}$, and $\Gamma^{\mathrm H}_{\sigma}(\mathbf k)$ are the radiative collective decay eigenvalues of the homogeneous excitonic sheet \cite{Andreani1991,Tassone1992,AsenjoGarcia2017PRX, Wild2020Thesis}, with $\mathbf e_{\perp,\parallel}(\mathbf k)$ the corresponding transverse and longitudinal polarization vectors \cite{Glazov2014,Qiu2015,Gartstein2015}. Physically, $|\mathrm B_{\sigma}(\mathbf k)\rangle$ represents the normalized material excitation that maximizes the optical coupling to the zeroth diffraction order. At normal incidence, for a uniformly active material region, this corresponds to a spatially uniform, in-phase polarization within the material region. Since these states constitute the channels through which the zeroth-order field directly addresses the material, we refer to them as the \emph{zeroth-order Bragg doorways}. They span a $d_{\mathrm B}=2$ dimensional subspace of the COM--polarization Hilbert space and remain well defined outside the light cone, where the zeroth diffraction order itself becomes evanescent. The zeroth-order Bragg doorways define the projectors
\begin{subequations}
    \begin{align}
        \mathcal P_{\mathrm B}(\mathbf{k})
        &=
        \sum_{\sigma}
        |\mathrm B_{\sigma}(\mathbf{k})\rangle
        \langle\mathrm B_{\sigma}(\mathbf{k})|,
        \\
        \mathcal P_{\mathrm D}(\mathbf{k})
        &=
        \mathbb I-\mathcal P_{\mathrm B}(\mathbf{k}),
    \end{align}
    \label{eq:Bragg_Diffractive_Projectors_Main}
\end{subequations}
where $\mathcal P_{\mathrm D}$ projects onto the orthogonal complement of the zeroth-order Bragg doorway, which we refer to as the \emph{diffractive manifold}. Due to the nonorthogonality of the windowed plane waves, the Bragg doorways generally possess finite optical amplitudes in higher diffraction orders, as given by $\langle\Phi_{\mathbf Q}|\Phi_0\rangle/\sqrt{s}$. In contrast, material excitations within the diffractive manifold have a vanishing zeroth-order optical amplitude by construction. The Bragg--diffractive decomposition therefore partitions the material excitation space rather than its Fourier content, as established explicitly in \SMref{4}{Relation Between Material and Diffraction-Order Projectors}.

\subsection{Projected Zeroth-Order Bragg Doorway Response}
\begin{figure*}[tp]
    \centering
    \includegraphics[width=1\linewidth]{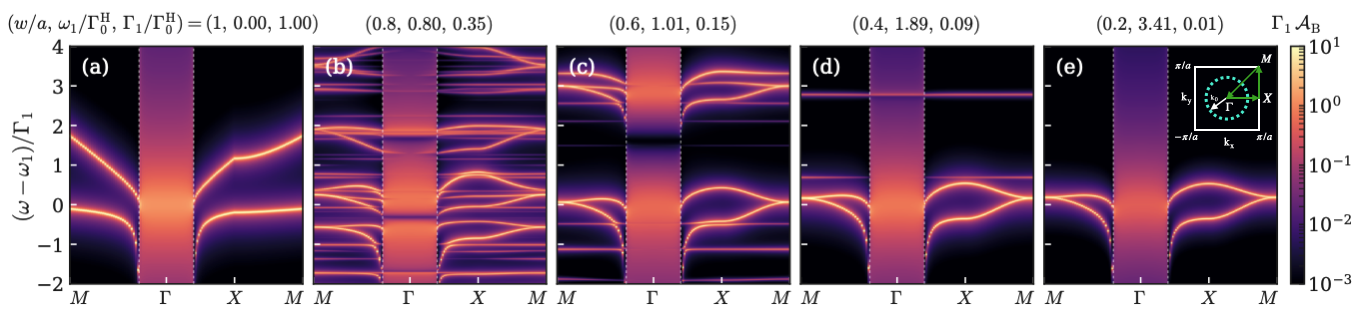}
    \caption{\textbf{Homogeneous Sheet $\rightarrow$ Multimode Response $\rightarrow$ Localized-Emitters.} Bragg-doorway spectral density $\mathcal{A}_{\rm B}(\mathbf{k},\omega)$ for $M_x/m_0 = 1$ and $a/\lambda_0=0.20$ along the path $M\rightarrow\Gamma\rightarrow X\rightarrow M$ of the first Brillouin zone [inset in (e)], for (a) the unmodulated homogeneous sheet ($w/a=1$) and progressively confined material regions (b) $w/a=0.8$, (c) $0.6$, (d) $0.4$, and (e) $0.2$. Each panel is referenced to its dominant lowest-motional resonance, $(\omega-\omega_1)/\Gamma_1$, where $\omega_1-i\Gamma_1/2$ is the pole at $\Gamma$ with the largest overlap with the lowest confined motional mode $\varphi_{11}$; the corresponding values of $(w/a,\omega_1/\Gamma_0^{\rm H},\Gamma_1/\Gamma_0^{\rm H})$ are indicated above each panel. White dashed lines mark the free-space light cone $|\mathbf{k}|=\mathrm{k}_0=2\pi/\lambda_0$. For intermediate confinement several motional states remain within the collective-interaction window and the Bragg-doorway weight is distributed among multiple hybridized branches. For smaller material regions the kinetic energy ladder becomes increasingly resolved and the response approaches the localized-emitter limit, leaving one dominant branch for each in-plane polarization. A homogeneous linewidth $\gamma_{\rm nr}=0.01\,\Gamma_1$ is included for visibility and does not modify the underlying crossover.}
    \label{fig:bright_spectral_density}
\end{figure*}
To probe the collective response at a fixed Bloch momentum $\mathbf k$, we will consider a weak coherent electromagnetic drive and evaluate its field in the material plane for Eq.~\eqref{eq:General_Probe_Hamiltonian}.  In the linear-response regime its positive-frequency component may be replaced by the classical amplitude
\begin{equation}
    \begin{aligned}
        \langle\hat{\mathbf E}_{\rm in}^{+}(\boldsymbol{\rho},t)\rangle
        ={}&
        \mathbf E_{\rm in}^{+}(\boldsymbol{\rho},t)
        =
        e^{i\mathbf{k}\cdot\boldsymbol{\rho}}
        \sum_{\sigma=\perp,\parallel}
        \mathbf e_{\sigma}(\mathbf{k})
        \mathcal E_{\sigma}(\mathbf{k},t),
        \\
        \mathcal E_{\sigma}(\mathbf{k},t)
        ={}&
        \int\frac{d\omega}{2\pi}\,
        \mathcal E_{\sigma}(\mathbf{k},\omega)
        e^{-i\omega t},
    \end{aligned}
    \label{eq:Incident_Probe_Field_Main}
\end{equation}
with $\mathbf E_{\rm in}^{-}=(\mathbf E_{\rm in}^{+})^{*}$, and is independent of whether the corresponding zeroth diffraction order is radiative or evanescent. The spatial phase of the probe selects the same Bloch momentum $\mathbf k$ in the motional basis, while its overlap with mode $\nu$ is given by the zeroth-order optical form factor $P_{\nu0}^{*}(\mathbf k)$. The probe thus couples to the collective system through the zeroth-order Bragg doorways $|\mathrm B_{\sigma}(\mathbf k)\rangle$ defined above and yields,
\begin{equation}
    \hat{\mathcal H}_{\mathrm{probe}}(\mathbf{k},t)
    =
    -
    \sum_{\sigma}
    \left[
    \Omega_{\sigma}(\mathbf{k},t)
    \hat{\mathrm B}_{\sigma}^{\dagger}(\mathbf{k})
    +
    \mathrm{H.c.}
    \right],
    \label{eq:Bright_Probe_Hamiltonian_Main}
\end{equation}
where $\Omega_{\sigma}(\mathbf{k},t) = \sqrt{N\mathcal F_0 S_0}\, \mathcal E_{\sigma}(\mathbf{k},t)/\hbar$ is the corresponding probe Rabi frequency. For a monochromatic component of the probe, the collective response is governed by the retarded resolvent
\begin{equation}
    \bar{\boldsymbol{\mathcal G}}(\mathbf{k},\omega)
    =
    \left[
    (\omega+i0^{+})\mathbb I
    -
    \bar{\boldsymbol{\mathcal H}}^{\mathrm{eff}}(\mathbf{k})
    \right]^{-1},
    \label{eq:Collective_Retarded_Resolvent_Main}
\end{equation}
and define $\omega_n(\mathbf{k}) = \Delta_n(\mathbf{k}) - i\Gamma_n(\mathbf{k})/2$ as the collective poles of $\bar{\boldsymbol{\mathcal G}}(\mathbf{k},\omega)$, equivalently the eigenvalues of $\bar{\boldsymbol{\mathcal H}}^{\mathrm{eff}}(\mathbf{k})$.

A response associated to an excitation and detection through the zeroth-order Bragg doorway is obtained by projecting the full resolvent onto the $\mathrm B$ subspace,
\begin{equation}
    \bar{\boldsymbol{\mathcal G}}^{\mathrm B}(\mathbf{k},\omega)
    =
    \mathcal P_{\mathrm B}(\mathbf{k})
    \bar{\boldsymbol{\mathcal G}}(\mathbf{k},\omega)
    \mathcal P_{\mathrm B}(\mathbf{k}),
    \label{eq:Bright_Projected_Resolvent_Main}
\end{equation}
with matrix elements $\mathcal G^{\mathrm B}_{\sigma\sigma'} = \langle \mathrm B_{\sigma}| \bar{\boldsymbol{\mathcal G}} |\mathrm B_{\sigma'}\rangle$ which encode how an excitation injected through a zeroth-order Bragg doorway is scattered through the diffractive manifold and subsequently recouples to a zeroth-order doorway polarization. This structure follows directly from the Feshbach projection of the zeroth-order Bragg doorway and its orthogonal diffractive manifold \cite{Feshbach1962},
\begin{subequations}
    \begin{align}
        \bar{\boldsymbol{\mathcal G}}^{\mathrm B}
        &=
        \left[
        (\omega+i0^+)\mathbb I_{\mathrm B}
        -
        \bar{\boldsymbol{\mathcal H}}_{\mathrm{BB}}
        -
        \bar{\boldsymbol{\Sigma}}^{\mathrm D}
        \right]^{-1},
        \\
        \bar{\boldsymbol{\Sigma}}^{\mathrm D}
        &=
        \bar{\boldsymbol{\mathcal H}}_{\mathrm{BD}}
        \left[
        (\omega+i0^+)\mathbb I_{\mathrm D}
        -
        \bar{\boldsymbol{\mathcal H}}_{\mathrm{DD}}
        \right]^{-1}
        \bar{\boldsymbol{\mathcal H}}_{\mathrm{DB}},
    \end{align}
    \label{eq:Feshbach_Bright_Resolvent_Main}
\end{subequations}
where $\bar{\boldsymbol{\mathcal H}}_{XY} = \mathcal P_X \bar{\boldsymbol{\mathcal H}}^{\mathrm{eff}} \mathcal P_Y$ for $X,Y\in\{\mathrm B,\mathrm D\}$. Because the collective decay operator $\bar{\boldsymbol{\Gamma}}$ has support only in the $\mathcal P_{\mathrm B}$ subspace, the projected Hamiltonian $\bar{\boldsymbol{\mathcal H}}_{\mathrm{DD}}$ is Hermitian. We may therefore write $ \bar{\boldsymbol{\mathcal H}}_{\mathrm{DD}} |\mathrm D_\mu\rangle = \omega_{\mathrm D,\mu} |\mathrm D_\mu\rangle,\; \omega_{\mathrm D,\mu}\in\mathbb R, $ so that the diffractive manifold's self-energy admits the spectral-pole decomposition
\begin{equation}
    \bar{\boldsymbol{\Sigma}}^{\mathrm D}(\mathbf k,\omega)
    =
    \sum_\mu
    \frac{
    \mathbf V_\mu(\mathbf k)
    \mathbf V_\mu^\dagger(\mathbf k)
    }{
    \omega-\omega_{\mathrm D,\mu}(\mathbf k)+i0^+
    },
    \label{eq:Feshbach_Dark_Selfenergy_Main}
\end{equation}
with $[\mathbf V_\mu]_\sigma = \langle\mathrm B_\sigma| \bar{\boldsymbol{\mathcal H}}^{\mathrm{eff}} |\mathrm D_\mu\rangle$. Since the Bragg-doorway subspace has dimension $d_{\mathrm B}=2$, the projected response is, in general, a two-channel polarization problem. Both $\bar{\boldsymbol{\mathcal G}}^{\mathrm B}$ and $\bar{\boldsymbol{\Sigma}}^{\mathrm D}$ are therefore $2\times2$ matrices in the $\{\perp,\parallel\}$ doorway basis,
\begin{equation}
    \bar{\boldsymbol{\Sigma}}^{\mathrm D}(\mathbf k,\omega)
    =
    \begin{pmatrix}
        \Sigma^{\mathrm D}_{\perp\perp} &
        \Sigma^{\mathrm D}_{\perp\parallel}\\
        \Sigma^{\mathrm D}_{\parallel\perp} &
        \Sigma^{\mathrm D}_{\parallel\parallel}
    \end{pmatrix}.
    \label{eq:Dark_Selfenergy_Polarization_Main}
\end{equation}
The off-diagonal elements describe processes in which an excitation enters through one zeroth-order doorway polarization, propagates through the diffractive manifold, and returns through the orthogonal zeroth Bragg order doorway polarization. At a general Bloch momentum there is no requirement for the off-diagonal amplitudes to vanish, so the Bragg-doorway response is intrinsically multichannel in polarization \cite{Mies1968,Miroshnichenko2010}.

\section{From a Homogeneous Sheet to a Localized-Emitter Array}
\label{sec:Hom_to_Dipole}
\subsection{Bragg-Doorway Spectral Density}
The poles of $\bar{\boldsymbol{\mathcal G}}^{\mathrm B}$ determine the collective resonances that possess finite Bragg-doorway weight, while their residues determine how that weight is distributed in frequency and polarization. We therefore define the corresponding matrix spectral density as~\cite{EngelhardtCao2022}
\begin{equation}
    \bar{\boldsymbol{\mathcal A}_{\mathrm B}}(\mathbf{k},\omega)
    =
    -\frac{1}{\pi}
    \operatorname{Im}
    \left[
    \bar{\boldsymbol{\mathcal G}}^{\mathrm B}(\mathbf{k},\omega)
    \right],
    \label{eq:Bright_Matrix_Spectral_Function_Main}
\end{equation}
and use the polarization-averaged scalar quantity $\mathcal A_{\mathrm B} = \operatorname{Tr}_{\mathrm B} [\bar{\boldsymbol{\mathcal A}_{\mathrm B}}]/2$. Inside the light cone, these doorways coincide with radiating far-field polarization channels, whereas outside the light cone the same projection remains well defined with the zeroth diffraction order remaining evanescent. Figure~\ref{fig:bright_spectral_density} shows how this redistribution evolves continuously as the material region's area $|\mathcal{M}_0|$ is decreased. The homogeneous sheet contains the collective excitonic dispersion [Fig.~\ref{fig:concept_overview}(a), Fig.~\ref{fig:bright_spectral_density}(a)], while a conventional atom array contains only a single local optical degree of freedom per polarization in each unit cell [Fig.~\ref{fig:concept_overview}(c), Fig.~\ref{fig:bright_spectral_density}(e)]. The strongly modulated finite-mass system thus interpolates between these two limits. When several of these motional levels remain within the collective-interaction scale, the coherent light-mediated coupling redistributes the zeroth-order Bragg-doorway weight among multiple collective resonances, producing the multimode structure visible in Figs.~\ref{fig:bright_spectral_density}(b,d).

As the material region is reduced further, the confinement energy grows as $w^{-2}$ and the higher kinetic energy levels are progressively pushed away from the collective-interaction window. The spectral weight then re-concentrates into the lowest doorway-coupled resonance and the response approaches that of a localized-emitter or atom-array \cite{Shahmoon2017,Bettles2016} (\SMref{5}{Localized-Emitter Limit}), as seen in Figs.~\ref{fig:bright_spectral_density}(e). The intermediate regime is therefore distinguished by the coexistence of several motional states within the same collective optical window, rather than by a simple shift of the homogeneous-sheet or point-dipole resonance.

\subsection{Multimode Reflection}

Inside the light cone, the same Bragg-doorway projected resolvent determines the far-field response. For an incident field with amplitude $\mathcal E_{\sigma}(\mathbf k,\omega)$, the zeroth-order Fourier component of the induced sheet polarization is
\begin{equation}
    \mathbf P^{\rm 2D}(\mathbf k,\omega)
    =
    -\frac{s\mathcal F_0}{\hbar}
    \sum_{\sigma,\sigma'}
    \mathbf e_{\sigma}(\mathbf k)
    \mathcal G^\mathrm{B}_{\sigma\sigma'}(\mathbf k,\omega)
    \mathcal E_{\sigma'}(\mathbf k,\omega),
    \label{eq:Bright_Induced_Polarization_Main}
\end{equation}
where $\sigma\in\{\perp,\parallel\}$ labels the two zeroth-order doorway polarizations. Equation~\eqref{eq:Bright_Induced_Polarization_Main} makes the input--output structure explicit, the free-space incident field, with in-plane momenta inside the light cone $|\mathbf{k}|<\mathrm{k}_0$, enters through the zeroth-order Bragg doorway, undergoes excursions through the diffractive manifold given by $\bar{\boldsymbol{\mathcal G}}^{\mathrm B}$, and recouples to the outgoing zeroth-order polarization channels through the induced sheet polarization. Matching the induced sheet polarization $\mathbf P^{2\mathrm D}(\mathbf k,\omega)$ to the outgoing free-space modes yields the reflection matrix, as derived in \SMref{6}{Derivation of the Reflection and Transmission Matrices}, \cite{Shahmoon2017,Zeytinoglu2017,Back2018,Perczel2017PRA,Scuri2018},
\begin{equation}
    \mathbf r(\mathbf k,\omega)
    =
    -i\frac{s}{2}
    \sqrt{\bar{\boldsymbol\Gamma}^{\rm H}(\mathbf k)}
    \,
    \bar{\boldsymbol{\mathcal G}}^\mathrm{B}(\mathbf k,\omega)
    \,
    \sqrt{\bar{\boldsymbol\Gamma}^{\rm H}(\mathbf k)} .
    \label{eq:Reflection_Matrix_Main}
\end{equation}
\begin{figure}
    \centering
    \includegraphics[width=1\linewidth]{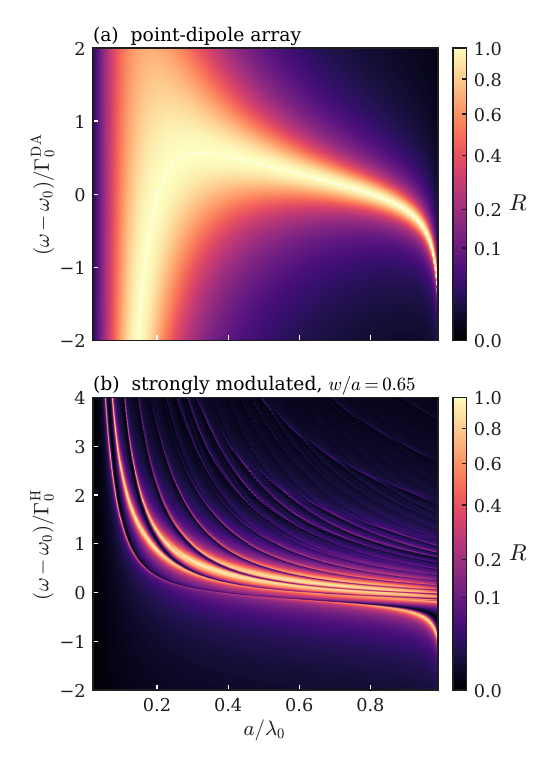}
    \caption{\textbf{Emergence Of Multimode Reflection Resonances.} Normal-incidence reflectance $R$ versus detuning and lattice constant $a/\lambda_0$ for (a) a localized-emitter array, with detuning in units of the single-emitter decay rate $\Gamma_0^{\rm DA}$~\cite{Shahmoon2017}, and (b) the strongly modulated square material case at $w/a=0.65$ and $M_x/m_0 = 1$, with detuning in units of $\Gamma_0^{\rm H}$. The point-emitter array supports a single perfect-reflection branch. The finite-size patches instead supports a sequence of distinct perfect reflection resonances inherited from the multimode Bragg-doorway spectrum. In (b), a homogeneous linewidth $\gamma_{\rm nr}=0.01\,\Gamma_0^{\rm H}$ is included for better visibility suppressing only resonances narrower than this scale. Taking $\gamma_{\mathrm{nr}} \to 0^+$ reproduces the exact spectrum seen in Fig.~\ref{fig:fano_doorway}(b).}
    \label{fig:multimode_reflection}
\end{figure}
\begin{figure*}[t]
    \centering
    \includegraphics[width=1\linewidth]{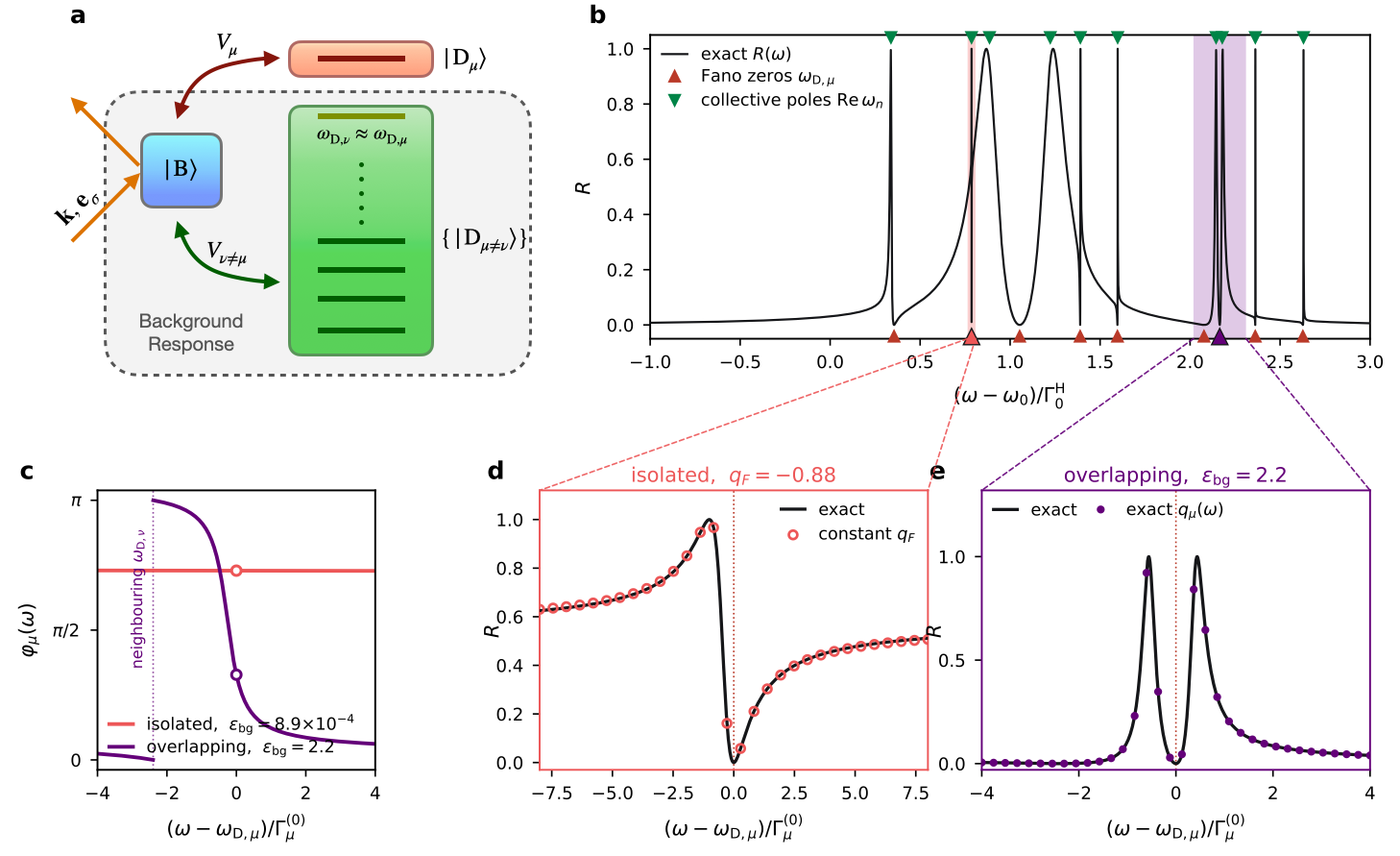}
    \caption{\textbf{Fano--Feshbach Interference Generated By The Diffractive Manifold.} \textbf{(a)} Zeroth-order Bragg doorway $|\mathrm B\rangle$ coupled to a selected diffractive state $|\mathrm D_\mu\rangle$ and to the remaining diffractive manifold, which together form the background against which the selected resonance interferes. \textbf{(b)} Exact normal-incidence reflectance (black), diffractive-state frequencies $\omega_{\mathrm D,\mu}$ giving the lossless reflection zeros (red), and real parts of the collective poles (green). Shaded regions mark representative isolated and overlapping resonances. \textbf{(c)} Phase of the corresponding background response for the two selected resonances. The isolated case varies weakly across the resonance, whereas the overlapping case is strongly dispersive because of nearby diffractive states. \textbf{(d)} For the isolated resonance, a constant-background Fano profile reproduces the exact reflectance. \textbf{(e)} For the overlapping resonance, retaining the frequency dependence of the background is required to recover the full response. Figure parameters: square patch of width $w/a = 0.65$, mass $M_x/m_0 = 1$, inter-patch spacing $a/\lambda_0 = 1/5$ and homogeneous non-radiative decay $\gamma_{\mathrm{nr}} \to 0^+$.}
    \label{fig:fano_doorway}
\end{figure*}
The reflected intensity is then obtained from $\mathbf r^\dagger\mathbf r$, and at normal incidence the two polarization channels are degenerate so that the reflectance reduces to $R(\omega)\equiv|r(\mathbf{k} = 0, \omega)|^2$. The Bragg-doorway spectral density therefore identifies the collective resonances carrying zeroth-order optical weight, while the reflection spectrum additionally weights those resonances by their coupling to the radiatively propagating free-space channels.

The reflection intensity in Fig.~\ref{fig:multimode_reflection} exposes a regime that is not present in the conventional localized-emitter description. An atomic array produces a single collective reflection branch per polarization since each unit cell contains only one local optical resonance [Fig.~\ref{fig:concept_overview}(c)]~\cite{Shahmoon2017}. However, once the exciton's motion is retained, several of its motional states become coherently mixed, can acquire finite zeroth-order Bragg-doorway radiative weight within the same spectral window, and generate their own high-reflectance branches. The resulting reflection spectrum for the periodically patterned sheet therefore reveals a genuinely multimode collective optical system rather than a localized-emitter array with a shifted resonance.

\section{Fano--Feshbach Interference of Collective Modes}
\label{sec:Fano}

The multimode reflection spectrum in Fig.~\ref{fig:multimode_reflection} presents a structure of asymmetric line-shapes with sharp transitions between perfect reflection and perfect transmission. To understand the origin of these spectral features, we now return to the Feshbach-projected Bragg-doorway response and examine how the diffractive manifold modifies the observable reflection spectrum~\cite{Fano1961,Feshbach1958,Feshbach1962}.

\subsection{Collective Pole--Zero Structure and the Fano Background}

We begin at normal incidence, where the two in-plane Bragg-doorway polarizations are symmetry equivalent and the response may be reduced to a single scalar channel. In the absence of additional non-radiative loss, the projected resolvent can be written using Eqs.~\eqref{eq:Feshbach_Bright_Resolvent_Main} and \eqref{eq:Feshbach_Dark_Selfenergy_Main} as
\begin{equation}
    \mathcal G^{\mathrm B}(\omega)
    =
    \left[
    \omega-\mathcal H_{\mathrm{BB}}^{\mathrm{coh}}
    +\frac{i}{2}s\Gamma_0^{\mathrm H}
    -
    \sum_{\mu}
    \frac{|\mathrm V_\mu|^2}
    {\omega-\omega_{\mathrm D,\mu}+i0^+}
    \right]^{-1}.
    \label{eq:Scalar_Feshbach_Response_Main}
\end{equation}
Here $\omega_{\mathrm D,\mu}$ are the eigenfrequencies of the diffractive manifold self energy and $\mathrm V_\mu$ is the coherent coupling of the corresponding state to the zeroth-order Bragg doorway. Equation~\eqref{eq:Scalar_Feshbach_Response_Main} therefore treats all diffractive states on an equal footing. Its most direct consequence is that every coupled diffractive manifold state produces a zero of the Bragg-doorway response. As $\omega\rightarrow\omega_{\mathrm D,\mu}$, the corresponding diffractive manifold self-energy term diverges and gives,
\begin{equation}
    \mathcal G^{\mathrm B}(\omega_{\mathrm D,\mu})=0,
    \qquad
    r(\omega_{\mathrm D,\mu})=0,
    \label{eq:Fano_Zero_Main}
\end{equation}
where the reflection matrix relation follows from the normal-incidence reflection amplitude established in Eq.~\eqref{eq:Reflection_Matrix_Main}. Thus, the eigenfrequencies of the diffractive manifold appear directly as exact reflection zeros, the collective poles $\omega_n(\mathbf{k})$ remain the complex zeros of the full inverse resolvent $\bar{\boldsymbol{\mathcal{G}}}$, becoming perfect reflection resonances $r(\Delta_n) = e^{i\pi}$. The reflected intensity spectrum $R(\omega)$ thus contains an interlaced pole--zero structure rather than a simple sum of independent Lorentzian resonances [Fig~\ref{fig:fano_doorway}].

The physical interference can be exposed by focusing on one diffractive state $|\mathrm D_\mu\rangle$. Near its zero, its singular contribution may be separated from the remainder of Eq.~\eqref{eq:Scalar_Feshbach_Response_Main},
\begin{align}
    \left[\mathcal G^{\mathrm B}(\omega)\right]^{-1}
    =&
    \underbrace{
    \omega-\mathcal H_{\mathrm{BB}}^{\mathrm{coh}}
    +\frac{i}{2}s\Gamma_0^{\mathrm H}
    -
    \sum_{\nu\neq\mu}
    \frac{|\mathrm V_\nu|^2}
    {\omega-\omega_{\mathrm D,\nu}+i0^+}
    }_{\text{background seen by }|\mathrm D_\mu\rangle}
    \nonumber\\
    &-
    \underbrace{
    \frac{|\mathrm V_\mu|^2}
    {\omega-\omega_{\mathrm D,\mu}+i0^+}
    }_{\text{diffractive state of interest }|\mathrm D_\mu\rangle}
    \label{eq:Fano_Background_Split_Main}\\
    =&
    \left[\mathcal G^{\mathrm B}_{\mathrm{bg},\mu}(\omega)\right]^{-1}
    -\Sigma^{\mathrm D}_{\mu}(\omega).
    \nonumber
\end{align}
The selected resonance therefore interferes with a background that contains both the direct Bragg-doorway response and excursions through every other state of the diffractive manifold. In scattering language, the two coherent return pathways are the resonant excursion $|\mathrm B\rangle\rightarrow|\mathrm D_\mu\rangle\rightarrow|\mathrm B\rangle$ and the remaining doorway-dressed response. Their interference produces the Fano line shape as seen in Figure~\ref{fig:fano_doorway}(b)~\cite{Fano1961,Miroshnichenko2010,Lukyanchuk2010,Limonov2017}.
\subsection{Isolated and Overlapping Fano Resonances}
\begin{figure}
    \centering
    \includegraphics[width=1\linewidth]{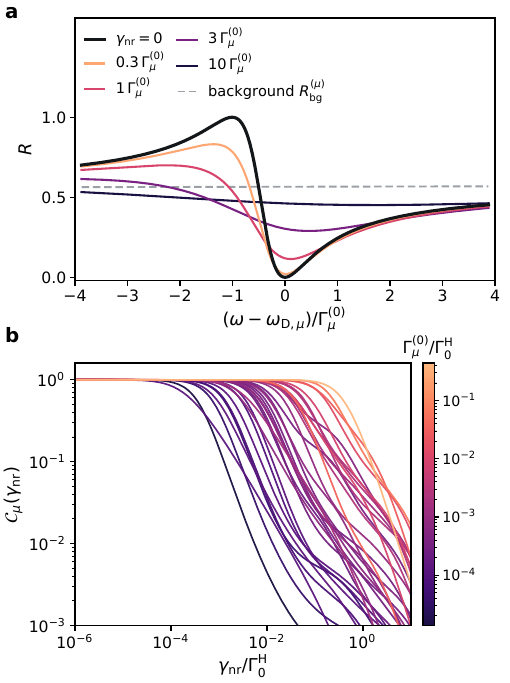}
    \caption{\textbf{Robustness of the Fano zeros against non-radiative broadening.} (a) Reflectance near the Fano zero presented in Fig.~\ref{fig:fano_doorway}(d) for increasing homogeneous linewidth $\gamma_{\rm nr}$, expressed relative to the estimated collective linewidth $\Gamma_\mu^{(0)}$ of the selected resonance. Non-radiative loss lifts the exact zero into a finite reflection minimum; the dashed line shows the corresponding background reflectance $|r_{\mathrm{bg},\mu}|^2$. The inset resolves the lossless zero on a logarithmic scale. (b) Fano-zero contrast $\mathcal C_\mu$ versus $\gamma_{\rm nr}/\Gamma_0^{\rm H}$ for 34 collective resonances, colored by their linewidth $\Gamma_\mu^{(0)}/\Gamma_0^{\rm H}$. Narrow resonances lose contrast first, whereas broader collective resonances remain visible to substantially larger non-radiative broadening, including $\gamma_{\rm nr}\sim\Gamma_0^{\rm H}$.}
    \label{fig:fano_broadening}
\end{figure}

A direct example of Fano interference can be seen in the spectral region highlighted in orange; for this isolated diffractive manifold state, the remaining terms in Eq.~\eqref{eq:Fano_Background_Split_Main} vary only weakly over the width of the resonance. The background may then be treated as locally constant [Fig.~\ref{fig:fano_doorway}(c)], and the reflection reduces to the familiar single-resonance Fano form with a constant asymmetry parameter $q_{\mathrm F,\mu}=\cot\varphi_\mu$, where $\varphi_\mu(\omega)= \arg([\mathcal G^{\mathrm B}_{\mathrm{bg},\mu}(\omega)]^{-1})$ is the background phase. This form accurately reproduces the exact response of the isolated diffractive manifold state [Fig.~\ref{fig:fano_doorway}(d)].

When an additional diffractive manifold state is spectrally proximate, the background itself becomes dispersive across the selected diffractive manifold resonance. The interference mechanism is unchanged, but the constant $q_{\mathrm F,\mu}$ reduction is no longer sufficient, since the neighboring states modify both the magnitude and phase of the background over the resonance window. This brings forth the overlapping, multilevel Fano regime illustrated in Fig.~\ref{fig:fano_doorway}(e)~\cite{Mies1968,Magunov2003}. The distinction is visible directly in Fig.~\ref{fig:fano_doorway}(c), where the background phase is nearly stationary for the isolated resonance but varies strongly for the overlapping one. We quantify the spectral variation of the background through the dimensionless parameter $\epsilon_{\mathrm{bg},\mu} = \Gamma_\mu^{(0)}|\partial_{\omega}\ln\mathcal G^{\mathrm B}_{\mathrm{bg},\mu}(\omega)|_{\omega=\omega_{\mathrm D,\mu}}$, where $\Gamma_\mu^{(0)}$ is the collective linewidth estimated by treating the background as constant at $\omega_{\mathrm D,\mu}$. For the isolated and overlapping resonances, $\epsilon_{\mathrm{bg},\mu}=8.9\times10^{-4}$ and $2.2$, respectively. The resulting picture is therefore natural; the diffractive manifold eigenstates sets the locations of the reflection zeros, while their spectral spacing determines whether each zero appears against a locally smooth or strongly dispersive Bragg-doorway background.

The exact reflection zeros discussed above rely on coherent interactions and are therefore lifted once the excitonic manifold acquires a non-radiative linewidth $\gamma_{\rm nr}$. As shown in Fig.~\ref{fig:fano_broadening}(a), a finite $\gamma_{\rm nr}$ converts the lossless zero into a finite reflection minimum, with the relevant competition set by the collective linewidth $\Gamma_\mu^{(0)}$ of the corresponding resonance. This behavior extends across the multimode spectrum [Fig.~\ref{fig:fano_broadening}(b)], where we quantify the visibility of each Fano zero through the contrast $\mathcal C_\mu=1-|r/r_{\mathrm{bg},\mu}|^2$, evaluated at $\omega=\omega_{\mathrm D,\mu}$ with the same non-radiative broadening in both responses, and where $r_{\mathrm{bg},\mu}$ denotes the background reflection amplitude. Narrow resonances lose contrast at comparatively weak broadening, whereas broader collective resonances remain spectroscopically visible to substantially larger $\gamma_{\rm nr}$. In particular, appreciable Fano contrast persists for the broader resonances even when $\gamma_{\rm nr}$ becomes comparable to the characteristic collective scale $\Gamma_0^{\rm H}$. The multimode Fano structure is therefore not restricted to the ideal purely radiative limit. Details of the Fano parameterizations are given in \SMref{7}{Fano--Feshbach Interference}.

\section{Control of the Multimode Collective Spectrum}
\label{sec:KE_Reshapes_Spectrum}

Having established the emergence of the multimode response and its associated Fano interference, we now turn to how this collective response can be controlled. We consider separately the role of the exciton's mass, the symmetry and shape of the material region, and the subsequent opening of the resulting collective states to radiation.

\subsection{Exciton Mass and Radiative Budget}
\begin{figure}
    \centering
    \includegraphics[width=1\linewidth]{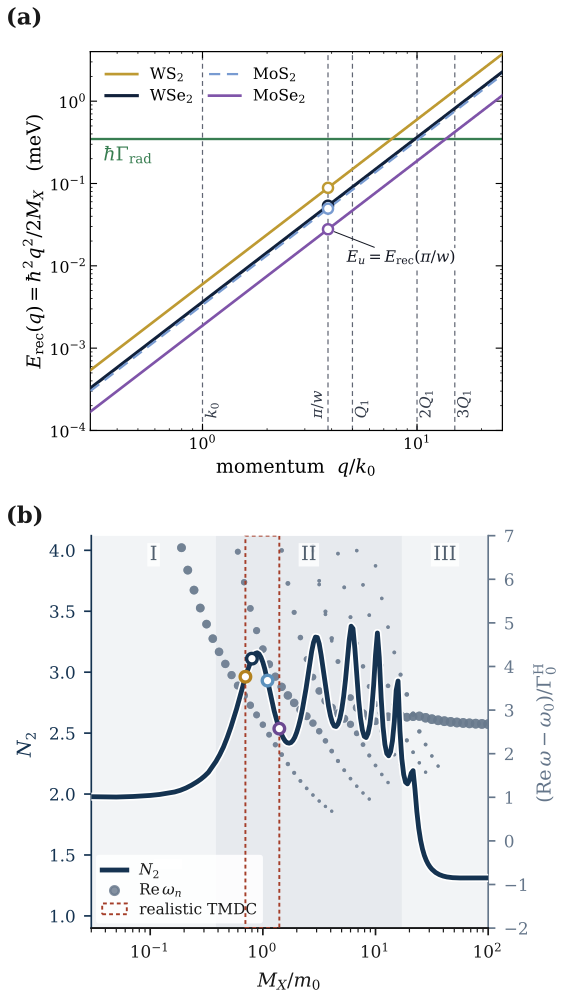}
    \caption{\textbf{Finite exciton mass reshapes the collective spectrum.} \textbf{(a)} Recoil $E_{\rm rec}(\mathrm q)$ for four TMDs with different masses $M_X/m_0$ where $m_0$ is the electron's rest mass. $\hbar\Gamma_{\rm rad}=\hbar/\tau_{\rm rad}$~\cite{Robert2016,Jakubczyk2016,Fang2019,Palummo2015} band span the four representative materials' intrinsic radiative rate monolayer ~\cite{Cadiz2017,Ajayi2017,Martin2020,Boule2020}.  Patterning supplies momentum scale $\pi/w$. Circles are the kinetic energies $E_{\rm rec}(\pi/w)=28$--$89~\mu$eV. \textbf{(b)} Participation number $N_2$ of the polarization normalized radiative shares $p_n$ (left axis), with the collective poles $\mathrm{Re}\,\omega_n$ (right axis; marker area $\propto p_n$, only $p_n\ge0.005$ shown) for a square patch.  Regions I--III mark the crossover from stiff ($N_2\sim 2$) through multimode ($N_2 \sim3.4$) to frozen ($N_2 \sim1.3$) radiative redistribution. Figure parameters: square patch of width $w/a = 0.65$, and inter-patch spacing $a/\lambda_0 = 1/5$ and homogeneous non-radiative decay $\gamma_{\mathrm{nr}} \to 0^+$.}
    \label{fig:mass_reconstruction}
\end{figure}
We notice that by taking the trace of Eq.~\eqref{eq:Radiative_Decay_Matrix},
\begin{equation}
    \operatorname{Tr}
    \bar{\boldsymbol{\Gamma}}(\mathbf{k})
    =
    s\,
    \operatorname{Tr}
    \bar{\boldsymbol{\Gamma}}^{\mathrm H}(\mathbf{k}),
    \label{eq:Radiative_Budget_Main}
\end{equation}
which fixes the total radiative weight available at each Bloch momentum; we refer to this conserved trace as the \emph{radiative sum rule}~\cite{Sokolov1992} and its corresponding total value as the \emph{radiative budget}. This gives a natural measure for the redistribution of the fixed radiative budget in Eq.~\eqref{eq:Radiative_Budget_Main} by how broadly it is shared among the collective poles. For the $n$th collective pole we define the normalized radiative share
\begin{equation}
    p_n(\mathbf k)
    =
    \frac{
    \Gamma_n(\mathbf k)
    }{
    s\,\operatorname{Tr}
    \bar{\boldsymbol{\Gamma}}^{\mathrm H}(\mathbf k)
    },
    \qquad
    \sum_n p_n(\mathbf k)=1 ,
    \label{eq:Normalized_Radiative_Share}
\end{equation}
together with the second-order participation number,
\begin{equation}
    N_2(\mathbf k)
    =
    \frac{1}{2}\left[
    \sum_n p_n^2(\mathbf k)
    \right]^{-1},
    \label{eq:N2_Radiative_Participation_Main}
\end{equation}
which measures the effective number of collective poles carrying the available radiative budget between both polarization channels. An increase in $N_2$ therefore signals that the radiative budget has been redistributed over a larger portion of the collective poles.

With this measure in hand, we now ask how the exciton's mass $M_X$ controls the redistribution. The first step to answer this question is to consider the competition between the exciton kinetic energy and the coherent collective interaction scale. For a homogeneous excitonic sheet, the recoil associated with an in-plane momentum $|\mathbf q|$ is $E_{\mathrm{rec}}(\mathrm q)=\hbar^2\mathrm q^2/2M_X$. For typical monolayer-TMDC exciton masses, the recoil evaluated at the free-space light cone, $E_{\mathrm{rec}}(\mathrm k_0)$, is at least three orders of magnitude smaller than the characteristic homogeneous radiative linewidths~\cite{Goryca2019,Kormanyos2015,Rasmussen2015,Moody2015,Selig2016,Cadiz2017,Ajayi2017,Martin2020,Boule2020}, as shown in Fig.~\ref{fig:mass_reconstruction}(a). Strong spatial modulation changes this comparison by introducing a confinement length scale. A material region of characteristic width \(w\), for example, introduces momenta of order \(\pi/w\), so that the corresponding kinetic energy can become comparable to the characteristic collective optical scale \(\hbar\Gamma_0^{\mathrm H}\). At higher diffraction orders, moreover, the kinetic energy scales as \(M_X^{-1}\), whereas the light-mediated interactions in Eq.~\eqref{eq:Projected_Self_Energy_Main} are independent of \(M_X\). Varying the exciton mass, therefore, tunes the kinetic energy ladder through an otherwise fixed collective-interaction scale and controls how many motional states can participate in the collective response.\\ \\ Since the exciton's mass varies substantially across material platforms, we consider a broad range of $M_X$ to expose the full mass dependence of the collective response. Figure~\ref{fig:mass_reconstruction}(b) reveals that the radiative participation varies non-monotonically across the broad mass range. For light masses, the kinetic energy ladder is spectrally "stiff"; its level spacing exceeds the coherent collective-coupling scale, so the response is dominated by well-resolved motional states and the radiative participation remains small. As \(M_X\) increases, the kinetic energy ladder starts to contract and several motional states enter the collective-coupling window, producing a multimode regime in which the radiative budget is distributed over the largest number of collective poles. At still larger masses, the kinetic scale becomes negligible, and the system approaches a "frozen" local-resonator limit, analogous to a conventional electromagnetically coupled metasurface~\cite{Holloway2012} forcing the response to re-concentrate into fewer collective modes. This interpretation is supported directly by the evolution of the collective poles and their associated radiative shares $p_n$ in Fig.~\ref{fig:mass_reconstruction}(b). In the "stiff" regime, the poles remain well separated and only a small number carries appreciable radiative share. As the kinetic energy ladder contracts through the intermediate-mass regime, several poles become energetically proximate, undergo pronounced avoided crossings, and share the fixed radiative budget over a broader portion of the poles. As $M_X/m_0 \gg 1$, the kinetic scale becomes negligible, the pole structure collapses toward the "frozen" limit, and the radiative weight re-concentrates into fewer collective modes. Together, Figs.~\ref{fig:mass_reconstruction}(a,b) show that exciton's motion controls how the light-mediated collective interaction is distributed across the kinetic energy manifold, leading to the highly non-perturbative effects seen in the collective spectrum.

\subsection{Symmetry-Controlled Redistribution of the Radiative Budget}
\label{sec:Spectral_Engineering}

\begin{figure}
    \centering
    \includegraphics[width=1\linewidth]{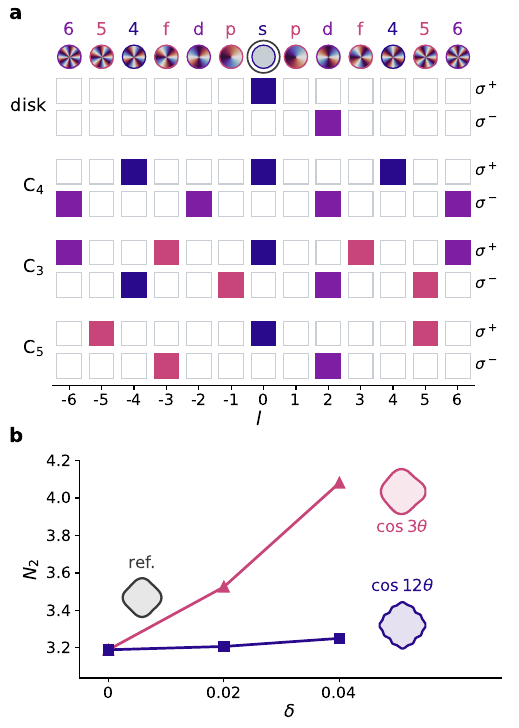}
    \caption{\textbf{Material Symmetry Selection Rules and Robustness.} a) Angular momenta sectors $l=0,\pm1,\ldots,\pm6$ coupled to the $\sigma^+$ Bragg doorway $(l',\sigma')=(0,+1)$ for the disk and for islands with $C_4$, $C_3$, and $C_5$ rotational symmetry. Filled cells satisfy $l+\sigma\equiv l'+\sigma'\pmod n$; the $\sigma^-$ doorway is related by $l\rightarrow-l$. (b) $N_2$ for a $C_4$ rounded square deformed at fixed area as $r(\theta)=R[1+\delta\cos(n\theta)]$. A $\cos3\theta$ deformation opens a low-order odd sector, while $\cos12\theta$ preserves the low-order $C_4$ selection rule.}
    \label{fig:selection_rules}
\end{figure}

The mass dependence above changes the kinetic-energy scale while leaving the square material region structure considered hitherto unchanged. We now turn to a complementary method where modifications of the geometry of the material region affect the collective response.

\subsubsection{Symmetry Selection Rules and Radiative Participation}
\label{sec:polarization_orbit}

We begin here with a circular material region $\mathcal M_0$ and will subsequently generalize to patches of different geometric symmetries. Its motional eigenfunctions may be labeled by angular momentum, $\phi_{\nu l}(\rho,\theta)=R_{\nu l}(\rho)e^{il\theta}$, with $|l|\in \mathbb{Z}_{\geq 0}$ corresponding to the familiar $s,p,d,\ldots$ sectors. At normal incidence, the zeroth-order Bragg doorway is spatially uniform and therefore begins in the $l=0$ manifold.

The coherent coupling out of this doorway is generated by the evanescent $\mathbf Q\neq0$ diffraction orders already contained in Eq.~\eqref{eq:Projected_Self_Energy_Main}. Expressing the coherent coupling in the circular polarization basis $\mathbf e_{\sigma}=(\mathbf e_x + i\sigma\mathbf e_y)/\sqrt2$ where $\sigma = \pm 1$, shows that the diagonal terms preserve circular polarization, whereas the off-diagonals describe cross-polarization coupling as detailed in \SMref{8}{Coherent Interactions in Circular Polarization Basis}. By considering the coherent coupling matrix elements between the motional-polarization states $|l,\sigma\rangle$ under rotation $\mathcal{R}_{\varphi}$, such that $\mathcal{R}_{\varphi}|l,\sigma\rangle = e^{-i(l + \sigma)\varphi}|l,\sigma\rangle$, selection rules emerge as,
\begin{equation}
    \begin{aligned}
    &\langle l', \sigma'|\mathcal{R}^{\dagger}_{\varphi}\bar{\boldsymbol{\Delta}}\mathcal{R}_{\varphi}|l,\sigma\rangle\\
    &\qquad= e^{i[(l' + \sigma') - (l + \sigma) ]\varphi}\langle l', \sigma'|\bar{\boldsymbol{\Delta}}|l,\sigma\rangle.
    \end{aligned}
    \label{eq:rotated_matrix_element}
\end{equation}
Only if the matrix elements remain independent of the overall induced rotation angle, can a non-zero coupling persist. For a material region belonging to the symmetry group $C_{nv}$ symmetry, the matrix elements instead yield the modular selection rule 
\begin{equation}
    l'+\sigma'=l+\sigma\pmod n.
    \label{eq:geometry_selection_rule}
\end{equation}
These selection rules characterize the electromagnetic interaction within an individual material region. As illustrated in Fig.~\ref{fig:selection_rules}(a), for example, a $C_{3v}$ symmetry permits coupling to $p$-like states, while the disk, square, and pentagonal symmetry classes considered here do not. While we restrict ourselves here to a square lattice, the symmetry of the underlying lattice can also modify the selection rules of the full collective system.

We test the robustness of the symmetry selection rules by deforming the boundary while keeping the material area, and hence the radiative budget, fixed. Starting from a $C_4$ rounded square, a $\cos3\theta$ perturbation changes the relevant symmetry and opens a low-order odd sector, whereas a $\cos12\theta$ perturbation preserves the low-order $C_4$ selection rule. As shown in Fig.~\ref{fig:selection_rules}(b), these material perturbations change the radiative participation considerably, while the latter induces minute changes despite producing a visibly corrugated boundary. The dominant effect is therefore not the amount of boundary distortion itself, but whether that distortion significantly changes the symmetry associated to $\mathcal{M}_0$.

\begin{figure}
    \centering
    \includegraphics[width=1\linewidth]{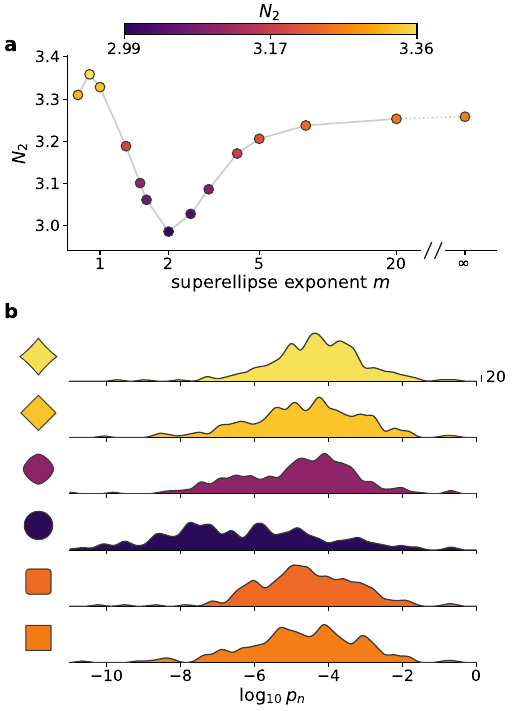}
    \caption{\textbf{Radiative Budget Redistribution Within $C_{4v}$ Superellipse Family.} (a) Participation $N_2$ versus superellipse exponent $m$ for $M_X/m_0=1$ at normal incidence. (b) Distributions of the normalized radiative shares, $\log_{10}p_n$, for superellipse regions ranging from concave ($m<1$, top) through the disk ($m=2$) to the square ($m\rightarrow\infty$, bottom), colored by $N_2$. All shapes have same area $|\mathcal{M}_0|/a^2 = 0.3 = s$, and thus start with same radiative budget.}
    \label{fig:superellipse}
\end{figure}
We now test how the radiative participation changes between the $C_{4v}$ superellipse family, for which the boundary can be varied continuously while preserving the same radiative budget and the same symmetry selection rules. Across the $C_{4v}$ superellipse family, the radiative budget is appreciably redistributed, with the participation $N_2$ exhibiting a non-monotonic dependence on the superellipse exponent $m$ [Fig.~\ref{fig:superellipse}(a)]. This behavior reflects the sensitivity of the Bragg-to-diffractive coherent coupling to the material geometry. An interesting comparison can be made between $m=1$ (diamond) and $m=\infty$ (square), which are geometrically equivalent up to a rotation relative to the lattice. Although the two configurations exhibit qualitatively similar distributions of the radiative share [Fig.~\ref{fig:superellipse}(b)], $N_2(m=1)>N_2(m=\infty)$. The smaller separation between neighboring material regions in the diamond configuration can enhance their evanescent electromagnetic interactions generating stronger coherent coupling and leading to higher redistribution of radiative weight among the collective modes.

\subsubsection{Symmetry-Enabled Cross-Polarization Fano Scattering}
\label{sec:multichannel_fano}
\begin{figure}[t]
    \centering
    \includegraphics[width=1\linewidth]{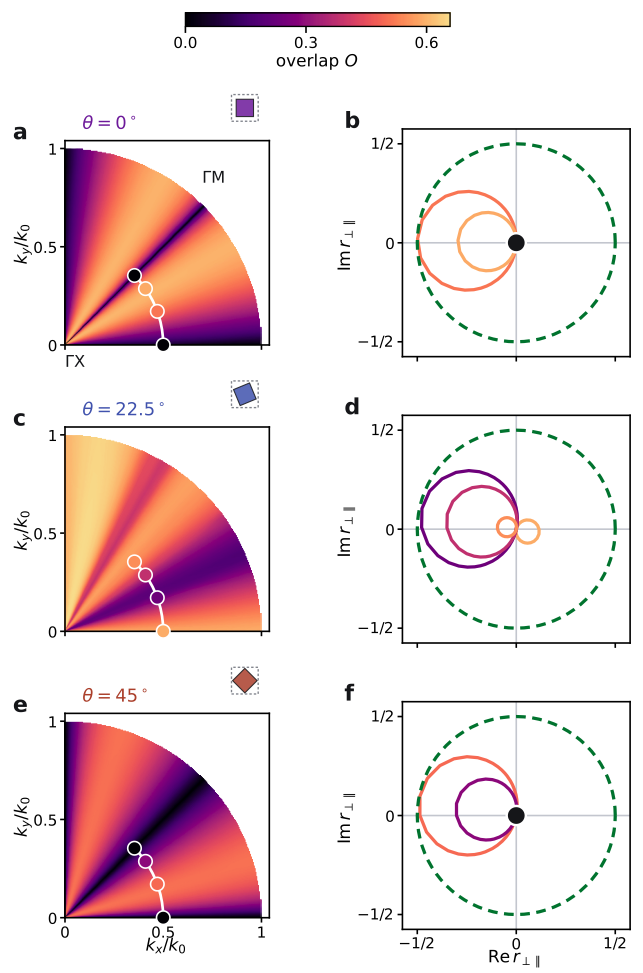}
    \caption{\textbf{Mirror-symmetry control of cross-polarized Fano scattering.} (a,c,e) Normalized overlap $\mathcal O(\mathbf k)$ [Eq.~\eqref{eq:Diffractive_Manifold_Overlap}] between the two Bragg-to-diffractive polarization couplings over the light cone for a square material region rotated by $\theta=0^\circ$, $22.5^\circ$, and $45^\circ$ relative to the lattice. The overlap vanishes along the mirror-invariant directions when the material and lattice share the corresponding mirror line, and becomes finite when that common symmetry is broken. Markers on $|\mathbf k|=0.5\,\mathrm{k}_0$ indicate the momenta followed in the right column. (b,d,f) Complex trajectories of the cross-polarized reflection amplitude $r_{\perp\parallel}(\omega)$ through an isolated collective resonance at the marked momenta, colored according to their overlap $\mathcal O$. The dashed green circle marks the unitary bound $|r_{\perp\parallel}|=1/2$.}
    \label{fig:Multichannel_Fano}
\end{figure}

Up to this point, our symmetry analysis has focused on normal incidence, we now move away from $\mathbf{k}=0$ and consider how the polarization structure evolves at finite in-plane momentum.

Along the high-symmetry directions $\Gamma X$ and $\Gamma M$ of the square lattice, the in-plane mirror reflection $\sigma_{\hat{\mathbf k}}$ across the axis defined by $\hat{\mathbf k}$  leaves both the Bloch momentum and the reciprocal lattice invariant. When the material region and the optical profile share this mirror symmetry, the motional eigenstates may be chosen with definite mirror parity, together with the covariance of the electromagnetic Green tensor under reflection, this implies $[\hat{\mathcal M}_{\hat{\mathbf k}}, \bar{\boldsymbol{\mathcal H}}^{\mathrm{eff}}(\mathbf k)]=0$, where $\hat{\mathcal M}_{\hat{\mathbf k}}$ acts on both the motional and polarization states. For $\mathbf Q=0$, the optical form-factor relation implies that only mirror-even motional states contribute to the Bragg doorways. Since the polarization vectors transform as $\mathbf e_{\parallel}\rightarrow+\mathbf e_{\parallel}$ and $\mathbf e_{\perp}\rightarrow-\mathbf e_{\perp}$, the two polarization doorways carry opposite mirror parities and consequently couple to disjoint parity sectors of the diffractive manifold, such that $V_{\perp\mu}V_{\parallel\mu}^{*}=0$. Thus, $\Sigma^{\mathrm D}_{\perp\parallel} =\Sigma^{\mathrm D}_{\parallel\perp}=0$, and the two polarization channels remain independent along these mirror-invariant directions. To test these symmetry-enabled cross polarizations, we rotate a square material region $\mathcal M_0(\theta)$ relative to the lattice and examine how the cross-polarization coupling changes as the common mirror symmetry is broken and subsequently restored.

To characterize the common coupling pathways contributing to $\Sigma^{\mathrm D}_{\perp\parallel}$ independently of their spectral positions and relative phases, we introduce the normalized coupling amplitudes $\mathrm v_{\sigma\mu}=\mathrm V_{\sigma\mu}/ (\sum_{\mu'}|\mathrm V_{\sigma\mu'}|^2)^{1/2}$. The triangle and Cauchy--Schwarz inequalities then yield
\begin{equation}
    \left|
    \sum_\mu \mathrm v_{\perp\mu}\mathrm v_{\parallel\mu}^{*}
    \right|
    \leq
    \underbrace{
    \sum_\mu |\mathrm v_{\perp\mu}||\mathrm v_{\parallel\mu}|
    }_{\mathcal O(\mathbf k)}
    \leq 1.
    \label{eq:Diffractive_Manifold_Overlap}
\end{equation}
The intermediate bound defines the overlap $\mathcal O(\mathbf k)= \langle\widetilde v_\perp(\mathbf k)| \widetilde v_\parallel(\mathbf k)\rangle$, where $|\widetilde v_\sigma\rangle= \sum_\mu|\mathrm v_{\sigma\mu}||\mathrm D_\mu\rangle$. This overlap quantifies the extent to which the two Bragg doorways access common diffractive states, independently of interference between the corresponding coupling pathways, such that when the mirror symmetry separates the two polarizations into opposite parity sectors it forces $\mathcal O=0$, whereas $\mathcal O \neq 0$ signals that the two doorway polarizations couple to common states of the diffractive manifold.

For $\theta=0^\circ$, the material and lattice mirror lines coincide and $\mathcal O$ vanishes along $\Gamma X$ and $\Gamma M$ [Fig.~\ref{fig:Multichannel_Fano}(a)] as expected. Rotating the square to $\theta=22.5^\circ$ breaks the common mirror symmetry and produces finite overlap throughout these directions [Fig.~\ref{fig:Multichannel_Fano}(c)]. At $\theta=45^\circ$, the mirror alignment is restored and the symmetry zeros reappear [Fig.~\ref{fig:Multichannel_Fano}(e)]. The corresponding cross-polarized resonances are shown in the complex $r_{\perp\parallel}$ plane in Figs.~\ref{fig:Multichannel_Fano}(b,d,f). Near an isolated collective pole $\omega_*=\Delta_*-i\Gamma_*/2$, the local response can be approximated to the single-pole form $r_{\perp\parallel}(\omega) =A+B/(\omega-\Delta_*+i\Gamma_*/2)$. As a function of real frequency, this single-pole form defines a conformal mapping of the real frequency axis onto a circle in the complex $r_{\perp\parallel}$ plane, $|r_{\perp\parallel} - (A - iB/\Gamma_*)| = |B|/\Gamma_*$. For the resonances shown here the non-resonant contribution is negligible, $A\approx 0$, so the trajectories pass through the origin and their diameter $2|B|/\Gamma_*$ gives the maximum cross-polarized amplitude attained across the resonance.

Once the common mirror symmetry is broken, the remaining limitation is given by unitarity. For the free-standing geometry considered here under $\gamma_{\mathrm{nr}} \to 0^+$, the scattering matrix implies $|r_{\perp\parallel}|\leq1/2$; the dashed green circle in Figs.~\ref{fig:Multichannel_Fano}(b,d,f) marks this bound, where several in plane momenta trajectories can be seen to closely approach it. Thus, breaking the  mirror symmetry of the square lattice structure does more than mix the two polarization channels, it can convert a symmetry-forbidden channel into a maximally enabled resonant polarization-conversion pathway, leading to great control of reflected cross-polarized light ~\cite{Monticone2013,Pfeiffer2013,Ballantine2020}.

\section{Near-Field Access to Collective Modes}
\label{sec:Purcell}
\begin{figure}
    \centering
    \includegraphics[width=1\linewidth]{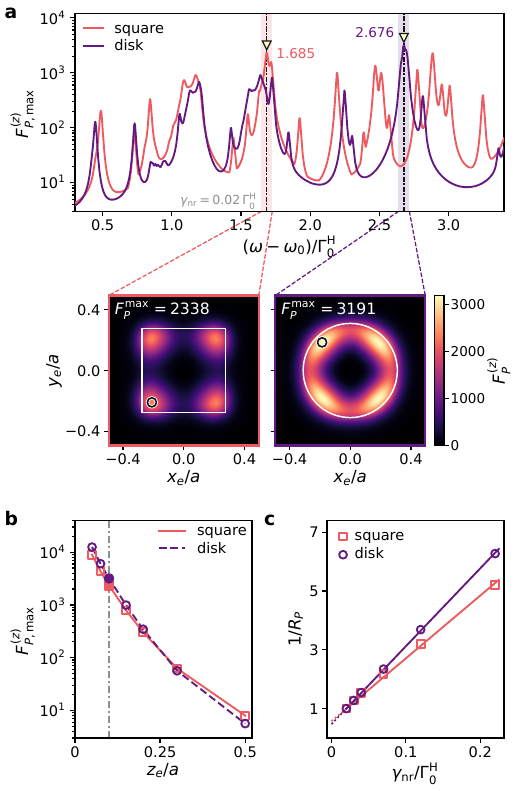}
    \caption{\textbf{Purcell enhancement from collective modes.} (a) Position-maximized Purcell factor $F^{(z)}_{P,\max}$ of a $z$-oriented dipole at $\mathrm z_e=0.1a$ versus detuning $(\omega-\omega_0)/\Gamma_0^{\rm H}$ for square and disk material regions of equal area $|\mathcal{M}_0|/a^2 = 0.3$ at $\gamma_{\rm nr}/\Gamma^{\mathrm{H}}_0=0.02$. Lower panels show maps of $F_P^{(z)}$ over the unit cell at the strongest resonance of each geometry ($F_P^{\max}=2338$ for the square and $3191$ for the disk); white outlines mark the material region. (b) Peak enhancement versus emitter height $\mathrm z_e/a$ at the maximum frequencies determined in (a), dashed-dot grey vertical line corresponds to $\mathrm{z}_e/a = 0.1$. (c) Robustness to homogeneous broadening, $1/R_P$ versus $\gamma_{\rm nr}/\Gamma_0^{\rm H}$; the solid lines shows the empirical form $1/R_P\approx 1+\gamma_{\rm nr}/\gamma_*$.}
    \label{fig:Purcell}
\end{figure}

A main use of for these polaritonic metasurfaces is the manipulation of the electromagnetic near-field modes which can be accessed locally through the spontaneous emission of a point dipole placed above the patterned excitonic layer.  For an emitter at $\mathbf r_e=(\boldsymbol{\rho}_e,\mathrm z_e)$ with unit dipole orientation $\mathbf d_e$, the Purcell factor is determined by the scattered electromagnetic Green tensor through $F_P=1+(6\pi/\mathrm{k}_0)\, \mathbf d_e^\dagger \operatorname{Im}[\bar{\mathbf G}_{\mathrm{sc}}(\mathbf r_e,\mathbf r_e;\omega)] \mathbf d_e$~\cite{Purcell1946,NovotnyHecht2012}. For the periodic excitonic sheet, the scattered Green tensor may be written in reciprocal space as~\cite{WylieSipe1984}
\begin{equation}
    \begin{aligned}
        &\bar{\mathbf G}_{\mathrm{sc}}
        (\mathbf r_e,\mathbf r_e;\omega)
        =
        \int_{\mathcal K}
        \frac{d^2\mathbf k}{(2\pi)^2}
        \sum_{\mathbf Q,\mathbf Q'}
        e^{i(\mathbf Q-\mathbf Q')\cdot\boldsymbol{\rho}_e}
        \\
        &\cdot
        \bar{\mathbf G}
        (\mathbf k+\mathbf Q,\mathrm z_e;\omega_0)
        \,
        \bar{\mathbf T}_{\mathbf Q\mathbf Q'}
        (\mathbf k,\omega)
        \,
        \bar{\mathbf G}
        (\mathbf k+\mathbf Q',-\mathrm z_e;\omega_0),
    \end{aligned}
    \label{eq:Purcell_Scattered_Green_Main}
\end{equation}
with the sheet scattering matrix (see \SMref{9}{Local Electromagnetic Response and Purcell Enhancement})
\begin{align}
    &\left[
    \bar{\mathbf T}_{\mathbf Q\mathbf Q'}
    (\mathbf k,\omega)
    \right]_{\alpha\beta}
    =\nonumber\\
    &-\Gamma_0^{\mathrm H}\mathrm{k}_0
    \sum_{\nu\nu'}
    P_{\nu\mathbf Q}(\mathbf k)
    \left[
    \bar{\boldsymbol{\mathcal G}}
    (\mathbf k,\omega)
    \right]_{\nu\alpha,\nu'\beta}
    P_{\nu'\mathbf Q'}^{*}(\mathbf k).
    \label{eq:Purcell_Tmatrix_Main}
\end{align}
Here $\bar{\boldsymbol{\mathcal G}}$ is the full collective resolvent introduced in Eq.~\eqref{eq:Collective_Retarded_Resolvent_Main}. This distinction from the projected Bragg-doorway response is important. At fixed Bloch momentum, a plane-wave probe couples through the zeroth diffraction order and is therefore described by the projected resolvent $\bar{\boldsymbol{\mathcal G}}^{\mathrm B}$, irrespective of whether that $\mathbf Q=0$ sector is radiative or evanescent. A spatially localized emitter, by contrast, contains a broad distribution of in-plane momenta and supplies Fourier components in higher reciprocal sectors $\mathbf k+\mathbf Q$. The emitter can therefore couple directly to components of the collective modes that lie outside the zeroth-order Bragg doorway, requiring the full collective resolvent $\bar{\boldsymbol{\mathcal G}}$ rather than its $\mathrm B$-projected form.

We focus on an out-of-plane emitter, $\mathbf d_e=\mathbf e_z$, for which $F_P^{(z)} = 1+(6\pi/\mathrm{k}_0) \operatorname{Im} [\bar{\mathbf G}_{\mathrm{sc}}]_{zz}$. At fixed height we maximize this response over the in-plane emitter position and denote the result by $F_{P,\max}^{(z)}(\omega,\mathrm z_e)$. At $\mathrm z_e=0.1a$ and homogeneous broadening $\tilde{\gamma}_{\mathrm{nr}}= 0.02\Gamma^{\mathrm{H}}_0$, the strongest enhancement occurs away from the material center and closer to the boundary region, reaching values of order $10^3$ for both square and circular geometries [Fig.~\ref{fig:Purcell}(a)].  The two geometries differ primarily in the spectral position and spatial structure of the enhanced modes rather than in the overall attainable magnitude.

The rapid height dependence in Fig.~\ref{fig:Purcell}(b) follows directly from Eq.~\eqref{eq:Purcell_Scattered_Green_Main}.  For $|\mathbf k+\mathbf Q|>\mathrm{k}_0$, the out-of-plane wavevector becomes $\mathrm{k}_z=i\kappa_{\mathbf Q}$, with $\kappa_{\mathbf Q} = \sqrt{|\mathbf k+\mathbf Q|^2-\mathrm{k}_0^2}$. Each propagation between the emitter and the sheet then contributes $e^{-\kappa_{\mathbf Q}\mathrm z_e}$, so that the corresponding round-trip contribution to the local response is suppressed approximately as $e^{-2\kappa_{\mathbf Q}\mathrm z_e}$.  The large enhancement is therefore a near-field effect associated with the evanescent reciprocal components that couple the emitter to the system's collective spectrum.

To characterize the resulting reduction through increases in homogeneous broadening we use the normalized response $R_P(\gamma_{\rm nr}) = [F_{P,\max}^{(z)}(\gamma_{\rm nr})-1]/ [F_{P,\max}^{(z)}(\tilde{\gamma}_{\rm nr})-1]$. Over the range shown in Fig.~\ref{fig:Purcell}(c), its inverse is well described by $1/R_P\approx 1+\gamma_{\rm nr}/\gamma_*$, indicating that the local enhancement is progressively limited once the homogeneous broadening becomes comparable to the effective collective linewidth $\gamma_*$.

\section{Summary and Outlook}

We have shown that polaritonic metasurfaces of modulated TMDs monolayers provide a versatile system to control collective optical responses. This encompasses both the familiar homogeneous sheet and the case of localized dipole arrays. In addition they open up regimes where the resulting collective resonances interfere through the common Bragg doorway and generate Fano--Feshbach structure.

The organization of this multimode spectra follows from the interplay between the kinetic energy and the symmetry of the material region. Considering different masses drives the system from a spectrally stiff regime, through a strongly multimode regime, and eventually toward a frozen local-resonator limit, while the symmetry of the material region restricts which motional states can participate throughout this evolution. Within a fixed symmetry class, changes in geometry further modify how strongly the symmetry-allowed states couple through the diffractive manifold, while away from normal incidence, breaking the common mirror symmetry between the material region and the lattice opens otherwise forbidden cross-polarized scattering pathways. Finally, the same collective manifold remains accessible beyond the far-field response, with its evanescent reciprocal components producing strong near-field Purcell enhancement for a nearby dipole emitter.

An important direction is to extend this control to dynamically reconfigurable structures, where the excitonic energy landscape, confinement, or symmetry can be modified in situ, such as temporal control of detunings in the material regions~\cite{Rubies_2022}. This level of control could allow the collective spectrum itself to be switched between distinct configurations and may ultimately enable information to be encoded in different symmetry, polarization, or topological sectors of the collective wavefunction. This suggests a route toward reconfigurable photonic elements and collective-state memories in which information is stored not only in the occupation of an optical mode, but in the spatial and symmetry structure of the excitation itself.

\begin{acknowledgments}
This work was supported by the U.S. Department of Energy (DOE), Office of Science, Basic Energy Sciences (BES), under Award $\#$DE-SC0026318. Parts of the numerical code were optimized with the assistance of generative AI tools ChatGPT ([6.2], OpenAI) and Claude ([Opus 5.5], Anthropic). The authors specified each calculation, reviewed the code, and verified the results against published benchmarks and analytical limits. 

\end{acknowledgments}

\bibliography{references}

\clearpage
\section*{Supplemental Material}

\setcounter{section}{0}
\setcounter{subsection}{0}
\setcounter{equation}{0}
\setcounter{figure}{0}
\setcounter{table}{0}
\renewcommand{\thesection}{S\arabic{section}}
\renewcommand{\thesubsection}{\thesection.\Alph{subsection}}
\renewcommand{\theequation}{S\arabic{equation}}
\renewcommand{\thefigure}{S\arabic{figure}}
\renewcommand{\thetable}{S\arabic{table}}
\renewcommand{\theHsection}{SM.\arabic{section}}
\renewcommand{\theHequation}{SM.\arabic{equation}}
\renewcommand{\theHfigure}{SM.\arabic{figure}}
\renewcommand{\theHtable}{SM.\arabic{table}}

\section{Electromagnetic Green Tensor Representation}
\label{sm:green}
Away from the source, the outgoing free-space Green tensor is~\cite{Yaghjian1980,Chew1995}
\begin{equation}
    \bar{\mathbf G}(\mathbf r,\mathbf r';\omega)
    =\left(\mathbb I_3+\frac{\nabla\nabla^{\mathsf T}}{(\omega/c)^2}\right)
    \frac{e^{i(\omega/c)|\mathbf r-\mathbf r'|}}{4\pi|\mathbf r-\mathbf r'|}.
\end{equation}
Within the source region, an infinitesimal exclusion volume $\mathcal V_0$ gives the weak field representation~\cite{Yaghjian1980,Lakhtakia1992}
\begin{align}
    &\mathbf E(\mathbf r,\omega)=\mathbf E_0(\mathbf r,\omega)\nonumber\\
    &+\mu_0\omega^2\lim_{\mathcal V_0\to0}
    \int_{\mathcal V\setminus\mathcal V_0}d^3\mathbf r'\;\bar{\mathbf G}(\mathbf r,\mathbf r';\omega)\mathbf P(\mathbf r',\omega)
    \nonumber\\
    &-\bar{\mathbf L}\mathbf P(\mathbf r,\omega)/\varepsilon_0,
    \label{eq:SM_Weak_Field_Representation}\\
    &\bar{\mathbf L}=\frac{1}{4\pi}\oint_{\partial\mathcal V_0}dS'\,
    \frac{\hat{\mathbf n}'(\mathbf r'-\mathbf r)^{\mathsf T}}
    {|\mathbf r'-\mathbf r|^3}.
    \label{eq:SM_Depolarization_Dyad}
\end{align}
For sufficiently smooth polarization, the disk-shaped exclusion volume parallel to the sheet gives $\bar{\mathbf L}=\hat{\mathbf z}\hat{\mathbf z}^{\mathsf T}$ in the thin-disk limit. The depolarization term thus vanishes for the in-plane polarization considered here. The Weyl representation~\cite{Chew1995,NovotnyHecht2012} is
\begin{align}
    \bar{\mathbf G}(\boldsymbol\rho,z;\omega_0)
    &=\int\frac{d^2\mathbf q}{(2\pi)^2}
    e^{i\mathbf q\cdot\boldsymbol\rho}\bar{\mathbf G}(\mathbf q,z;\omega_0),\\
    \bar{\mathbf G}(\mathbf q,z;\omega_0)
    &=\frac{ie^{i\mathrm{k}_z|z|}}{2\mathrm{k}_z}
    \left(\mathbb I_3-\frac{\mathbf K^\pm\mathbf K^{\pm\mathsf T}}{\mathrm{k}_0^2}\right),
    \quad z\neq0,
    \label{eq:SM_ThreeD_Weyl_Green}
\end{align}
where $\mathbf K^\pm=\mathbf q\pm\mathrm{k}_z\hat{\mathbf z}$, with the sign of $z$, and $\mathrm{k}_z=\sqrt{\mathrm{k}_0^2-|\mathbf q|^2+i0^+}$ on the outgoing branch. Its in-plane block at the material plane is
\begin{equation}
    \bar{\mathbf G}(\mathbf q,0;\omega_0)=\frac{i}{2\mathrm{k}_z}
    \left(\mathbb I_2-\frac{\mathbf q\mathbf q^{\mathsf T}}{\mathrm{k}_0^2}\right).
    \label{eq:SM_InPlane_Weyl_Green}
\end{equation}
The collective interaction is $-\Gamma_0^{\mathrm H}\mathrm{k}_0\bar{\mathbf G}$, with $\Gamma_0^{\mathrm H}=\mathcal F_0\mathrm{k}_0/(\varepsilon_0\hbar)$ as provided in the main text.

\section{Collective Hamiltonian in Motional Basis}
\label{sm:COM_projection}
Writing the internal coordinates as $\boldsymbol\rho=\boldsymbol\rho_j+\mathbf u$, $\boldsymbol\rho'=\boldsymbol\rho_l+\mathbf v$, and inserting the local COM expansion into the real-space collective Hamiltonian yields
\begin{align}
    \hat{\mathcal H}_{\mathrm{coll}}&=\sum_{j,l,\nu,\nu'}
    \hat{\mathbf b}_{j\nu}^\dagger\cdot
    \bar{\boldsymbol{\mathcal H}}^{\mathrm{coll}}_{\nu\nu'}(\mathbf R)
    \cdot\hat{\mathbf b}_{l\nu'},\label{eq:SM_cell_coll}\\
    \bar{\boldsymbol{\mathcal H}}^{\mathrm{coll}}_{\nu\nu'}(\mathbf R)
    &=-\Gamma_0^{\mathrm H}\mathrm{k}_0
    \int_{\mathcal M_0}d^2\mathbf u\int_{\mathcal M_0}d^2\mathbf v\,
    \mathcal D^*(\mathbf u)\phi_\nu^*(\mathbf u)\nonumber\\
    &\quad\times\bar{\mathbf G}(\mathbf R+\mathbf u-\mathbf v,0;\omega_0)
    \mathcal D(\mathbf v)\phi_{\nu'}(\mathbf v),
    \label{eq:SM_cell_matrix}
\end{align}
where $\mathbf R=\boldsymbol\rho_j-\boldsymbol\rho_l$. The inverse Bloch transformation and $N^{-1}\sum_l e^{i(\mathbf k'-\mathbf k)\cdot\boldsymbol\rho_l}=\delta_{\mathbf k,\mathbf k'}$ yields independent Bloch blocks $\bar{\boldsymbol{\mathcal H}}^{\mathrm{coll}}_{\nu\nu'}(\mathbf k)=\sum_{\mathbf R}e^{-i\mathbf k\cdot\mathbf R}\bar{\boldsymbol{\mathcal H}}^{\mathrm{coll}}_{\nu\nu'}(\mathbf R)$ for the periodic array. Inserting the Weyl representation and using Poisson summation~\cite{AsenjoGarcia2017PRX},
\begin{equation}
    \sum_{\mathbf R}e^{i(\mathbf q-\mathbf k)\cdot\mathbf R}
    =\frac{(2\pi)^2}{A_0}\sum_{\mathbf Q}\delta^{(2)}(\mathbf q-\mathbf k-\mathbf Q),
    \label{eq:SM_Poisson}
\end{equation}
gives
\begin{align}
    &\sum_{\mathbf R}e^{-i\mathbf k\cdot\mathbf R}
    \bar{\mathbf G}(\mathbf R+\mathbf u-\mathbf v,0;\omega_0)\nonumber\\
    &\quad=\frac{1}{A_0}\sum_{\mathbf Q}\bar{\mathbf G}(\mathbf k+\mathbf Q,0;\omega_0)
    e^{i(\mathbf k+\mathbf Q)\cdot(\mathbf u-\mathbf v)}.
    \label{eq:SM_reciprocal_lattice_G}
\end{align}
The two spatial integrals in Eq.~\eqref{eq:SM_cell_matrix} now factorize into the optical form factors defined in the main text, giving
\begin{align}
    \bar{\boldsymbol{\mathcal H}}^{\mathrm{coll}}_{\nu\nu'}(\mathbf k)
    ={}&-\Gamma_0^{\mathrm H}\mathrm{k}_0\sum_{\mathbf Q}
    P_{\nu\mathbf Q}^*(\mathbf k)\nonumber\\
    &\times\bar{\mathbf G}(\mathbf k+\mathbf Q,0;\omega_0)P_{\nu'\mathbf Q}(\mathbf k).
    \label{eq:SM_projected_collective}
\end{align}

\section{Collective Response of a Homogeneous Excitonic Sheet}
\label{sm:homogeneous}
The in-plane Green tensor of Eq.~\eqref{eq:SM_InPlane_Weyl_Green} is diagonal in the basis $\mathbf e_\parallel=\mathbf q/|\mathbf q|$, $\mathbf e_\perp=\hat{\mathbf z}\times\mathbf e_\parallel$ (any orthonormal in-plane basis at $\mathbf q=0$). Defining $\bar{\mathrm{q}}=|\mathbf q|/\mathrm{k}_0$, its purely coherent response for $\bar{\mathrm{q}}>1$ and purely dissipative response for $\bar{\mathrm{q}}<1$ are, respectively,~\cite{Andreani1991,Ivchenko2005,Wild2018, Wild2020Thesis}
\begin{align}
    \frac{(\Delta_\perp^{\mathrm H},\Delta_\parallel^{\mathrm H})}{\Gamma_0^{\mathrm H}}
    &=\frac12\left(-\frac{1}{\sqrt{\bar{\mathrm{q}}^2-1}},\sqrt{\bar{\mathrm{q}}^2-1}\right),\;\; \bar{\mathrm{q}}>1,
    \label{eq:Homogeneous_Shifts}\\
    \frac{(\Gamma_\perp^{\mathrm H},\Gamma_\parallel^{\mathrm H})}{\Gamma_0^{\mathrm H}}
    &=\left(\frac{1}{\sqrt{1-\bar{\mathrm{q}}^2}},\sqrt{1-\bar{\mathrm{q}}^2}\right),\;\; \bar{\mathrm{q}}<1.
    \label{eq:Homogeneous_Decays}
\end{align}
The bare kinetic contribution is diagonal in physical momentum, giving
\begin{equation}
    \bar{\boldsymbol{\mathcal H}}_{\mathrm H}^{\rm eff}(\mathbf q)=
    \frac{\hbar|\mathbf q|^2}{2M_X}\mathbb I_2+
    \bar{\boldsymbol\Delta}^{\mathrm H}(\mathbf q)-\frac{i}{2}\bar{\boldsymbol\Gamma}^{\mathrm H}(\mathbf q).
\end{equation}

\section{Relation between material and diffraction-order projectors}
\label{sec:Material_Diffraction_Projectors}

Suppressing the polarization indices, let $|\mathbf Q\rangle$ denote the normalized plane waves $e^{i(\mathbf k+\mathbf Q)\cdot\boldsymbol\rho}/\sqrt{A_0}$ defined over the entire unit cell. The zeroth- and higher-order diffraction sectors define the orthogonal projectors
\begin{equation}
    \Pi_0=|0\rangle\langle0|,
    \qquad
    \Pi_{\neq0}=\mathbb I_{\mathcal A_0}-\Pi_0.
\end{equation}
The corresponding windowed plane waves are $|\Phi_{\mathbf Q}\rangle=\mathcal D^*|\mathbf Q\rangle$, where $\mathcal D$ is understood as a multiplication operator, and is extended by zero outside $\mathcal M_0$ as in the main text. Using $|\Phi_0\rangle=\sqrt{s}|\mathrm B\rangle$ and the completeness of the plane-wave basis, we obtain
\begin{subequations}
    \begin{align}
        \mathcal D^*\Pi_0\mathcal D
        &=s\mathcal P_{\mathrm B},
        \\
        \mathcal D^*\Pi_{\neq0}\mathcal D
        &=|\mathcal D|^2-s\mathcal P_{\mathrm B}.
    \end{align}
    \label{eq:Material_Diffraction_Projector_General}
\end{subequations}
For uniformly active material regions, $|\mathcal D|^2=\mathcal P_{\mathcal M}$, where $\mathcal P_{\mathcal M} =\sum_\nu|\phi_\nu\rangle\langle\phi_\nu| =\mathcal P_{\mathrm B}+\mathcal P_{\mathrm D}$. The above relations then reduce to
\begin{subequations}
    \begin{align}
        \mathcal P_{\mathcal M}\Pi_0\mathcal P_{\mathcal M}
        &=s\mathcal P_{\mathrm B},
        \\
        \mathcal P_{\mathcal M}\Pi_{\neq0}\mathcal P_{\mathcal M}
        &=\mathcal P_{\mathrm D}+(1-s)\mathcal P_{\mathrm B}.
    \end{align}
    \label{eq:Material_Diffraction_Projector_Relation}
\end{subequations}
Thus, the higher diffraction orders generally contain polarization components of both the Bragg doorway and the diffractive manifold. The two decompositions coincide for the uniformly active homogeneous sheet ($s=1$).

\section{Localized-Emitter Limit}
\label{app:General_2D_to_Discrete}
For a material region of size $\ell_j$, the conditions $\mathrm{k}_0\ell_j\ll1$, $\ell_j|\boldsymbol\nabla\mathbf E_0|/|\mathbf E_0|\ll1$, and $\ell_j/|\boldsymbol\rho_j-\boldsymbol\rho_l|\ll1$ allow the incident field and inter-region Green tensor to be evaluated at the region centers. If the kinetic energy level spacing $\Delta_{\mathrm{COM},j}\sim\hbar/(M_X\ell_j^2)$ also exceeds the optical interaction and probe frequency scales, the field may be projected onto its lowest motional state, $\hat{\mathbf f}(\boldsymbol\rho)\simeq\phi_{j0}(\boldsymbol\rho)\hat{\mathbf b}_j$. The corresponding dipole and single-emitter linewidth are
\begin{align}
    \wp_j&=\sqrt{\mathcal F_0}\int_{\mathcal M_j}d^2\boldsymbol\rho\,
    \mathcal D_j(\boldsymbol\rho)\phi_{j0}(\boldsymbol\rho),
    \label{eq:Effective_Island_Dipole}\\
    \Gamma_j^{\mathrm{DA}}&=\frac{|\wp_j|^2\mathrm{k}_0^3}{3\pi\varepsilon_0\hbar}.
\end{align}
The retained optical weight satisfies $|\wp_j|^2\leq\mathcal F_0 S_j$, where $S_j=\int_{\mathcal M_j}d^2\boldsymbol\rho\,|\mathcal D_j|^2$, with equality only if $\phi_{j0}\propto\mathcal D_j^*$. The off-site interaction becomes
\begin{align}
    \bar{\boldsymbol\Delta}_{jl}-\frac{i}{2}\bar{\boldsymbol\Gamma}_{jl}
    &\simeq-\frac{\mathrm{k}_0^2\wp_j^*\wp_l}{\varepsilon_0\hbar}
    \bar{\mathbf G}(\boldsymbol\rho_j-\boldsymbol\rho_l,0;\omega_0)
    \label{eq:Point_Island_Collective}\\
    &=-\frac{3\pi\Gamma_0^{\mathrm{DA}}}{\mathrm{k}_0}
    \bar{\mathbf G}(\boldsymbol\rho_j-\boldsymbol\rho_l,0;\omega_0),\quad j\neq l,
    \label{eq:Recovered_Discrete_Green}
\end{align}
where the last line holds for identical regions with the same dipole phase convention. This recovers the discrete dipole array~\cite{Lehmberg1970,Shahmoon2017,AsenjoGarcia2017PRX}; the local imaginary term is $-i\Gamma_j^{\mathrm{DA}}/2$, with the local coherent shift absorbed into the resonance.

\section{Derivation of the Reflection and Transmission Matrices}
\label{sm:reflection}
For a plane-wave drive, the local motional integral is $\sqrt{A_0}P_{\nu0}^*$ and the Bloch sum supplies $\sqrt N$. Thus the probe Hamiltonian comes out as given in the main text, with $\Omega_\sigma=\sqrt{N\mathcal F_0A_0s}\,\mathcal E_\sigma/\hbar$. The linear driven response satisfies $i\partial_t|\boldsymbol\beta\rangle=\bar{\boldsymbol{\mathcal H}}^{\rm eff}|\boldsymbol\beta\rangle-\sum_\sigma\Omega_\sigma|\mathrm B_\sigma\rangle$, where $[\boldsymbol\beta]_{\nu\alpha}=\langle\hat{\mathrm b}_{\nu\alpha}\rangle$. Projecting its Fourier solution onto the doorways gives
\begin{equation}
    \boldsymbol\beta_{\rm B}=-\frac{\sqrt{N\mathcal F_0A_0s}}{\hbar}
    \bar{\boldsymbol{\mathcal G}}^{\rm B}\boldsymbol{\mathcal E}.
    \label{eq:SM_driven_doorway}
\end{equation}
The Fourier components of the induced sheet polarization can then be given as,
\begin{align}
    \mathbf P_{\mathbf Q}^{2\rm D}&=\sqrt{\frac{\mathcal F_0}{NA_0}}
    \sum_\nu P_{\nu\mathbf Q}\langle\hat{\mathbf b}_\nu\rangle,
    \label{eq:SM_reciprocal_polarization}\\
    \mathbf p_0&=\sqrt{\frac{s\mathcal F_0}{NA_0}}\boldsymbol\beta_{\rm B}
    =-\frac{s\mathcal F_0}{\hbar}\bar{\boldsymbol{\mathcal G}}^{\rm B}\boldsymbol{\mathcal E},
    \label{eq:SM_Bright_Induced_Polarization}.
\end{align}
The zeroth-order Fourier component of the induced sheet polarization, denoted by $\mathbf P^{2\mathrm D}(\mathbf k,\omega)$ in the main text, is represented in the doorway polarization basis by $[\mathbf p_0]_\sigma =\mathbf e_\sigma^\dagger(\mathbf k) \mathbf P^{2\mathrm D}(\mathbf k,\omega)$. Inside the light cone the photon polarization vectors are $\boldsymbol\varepsilon_\perp^\pm=\mathbf e_\perp$ and $\boldsymbol\varepsilon_\parallel^\pm=(\mathrm{k}_z/\mathrm{k}_0)\mathbf e_\parallel\mp(|\mathbf k|/\mathrm{k}_0)\hat{\mathbf z}$. Their in-plane projection is $\mathbf C=\operatorname{diag}(1,\mathrm{k}_z/\mathrm{k}_0)$, so $\boldsymbol{\mathcal E}=\mathbf C\mathbf a^{\rm in}$. Projecting the zeroth-order scattered field from Eq.~\eqref{eq:SM_ThreeD_Weyl_Green} onto these photon polarizations gives
\begin{equation}
    \mathbf a^{\rm sc,\pm}=\frac{i\mathrm{k}_0^2}{2\varepsilon_0\mathrm{k}_z}\mathbf C\mathbf p_0
    =-\frac{is\Gamma_0^{\mathrm H}\mathrm{k}_0}{2\mathrm{k}_z}
    \mathbf C\bar{\boldsymbol{\mathcal G}}^{\rm B}\mathbf C\mathbf a^{\rm in}.
\end{equation}
Using $\bar{\boldsymbol\Gamma}^{\mathrm H}=\Gamma_0^{\mathrm H}(\mathrm{k}_0/\mathrm{k}_z)\mathbf C^2$ then gives
\begin{align}
    \mathbf r&=-\frac{is}{2}\sqrt{\bar{\boldsymbol\Gamma}^{\mathrm H}}
    \bar{\boldsymbol{\mathcal G}}^{\rm B}\sqrt{\bar{\boldsymbol\Gamma}^{\mathrm H}},
    \label{eq:SM_Reflection_Matrix}\\
    \mathbf t&=\mathbb I_{\rm B}+\mathbf r.
    \label{eq:Transmission_Matrix_Main}
\end{align}
The latter follows from the identical scattered amplitudes in the two half-spaces.

\section{Fano--Feshbach Interference}
\label{sm:fano}
In a scalar symmetry sector at normal incidence, write $g_\mu(\omega)\equiv\mathcal G_{\mathrm{bg},\mu}^{\mathrm B}(\omega)$ for the background resolvent obtained by omitting the $\mu$ diffractive state term $|V_\mu|^2/(\omega-\omega_{\mathrm D,\mu}+i0^+)$ from the diffractive self-energy. The corresponding reflection background is $r_{\mathrm{bg},\mu}=-is\Gamma_0^{\mathrm H}g_\mu/2$. The scalar Feshbach resolvent~\cite{Feshbach1958,Feshbach1962,Fano1961} immediately gives
\begin{equation}
    \frac{r}{r_{\mathrm{bg},\mu}}=\frac{\omega-\omega_{\mathrm D,\mu}+i0^+}
    {\omega-\omega_{\mathrm D,\mu}+i0^+-|V_\mu|^2g_\mu(\omega)}.
    \label{eq:SM_exact_fano_ratio}
\end{equation}
On the real axis away from background zeros, introduce $\varphi_\mu=\arg(g_\mu^{-1})$, $w_{\mathrm F,\mu}=|V_\mu|^2|g_\mu|$, and $u_\mu=(\omega-\omega_{\mathrm D,\mu})/w_{\mathrm F,\mu}$. The ratio becomes
\begin{align}
    &\frac{r}{r_{\mathrm{bg},\mu}}=\frac{u_\mu}{u_\mu-e^{-i\varphi_\mu}}
    =\frac{\varepsilon_\mu+q_{\mathrm F,\mu}}{\varepsilon_\mu+i},
    \label{eq:Energy_Dependent_Fano_SM}\\
    &\varepsilon_\mu=\frac{u_\mu-\cos\varphi_\mu}{\sin\varphi_\mu},\;\;
    q_{\mathrm F,\mu}=\cot\varphi_\mu
    =\frac{2\operatorname{Re}(g_\mu^{-1})}{s\Gamma_0^{\mathrm H}}.
\end{align}
All parameters generally depend on frequency~\cite{Fano1961,Mies1968,Magunov2003,Ott2013}. Freezing the background at $g_\mu^0=g_\mu(\omega_{\mathrm D,\mu})$ gives the estimated pole $\omega_\mu^{(0)}=\omega_{\mathrm D,\mu}+w_{\mathrm F,\mu}^0e^{-i\varphi_\mu^0}$, with linewidth $\Gamma_\mu^{(0)}=2w_{\mathrm F,\mu}^0\sin\varphi_\mu^0$; the superscript $0$ denotes evaluation at $\omega_{\mathrm D,\mu}$. The local background variation is measured by
\begin{equation}
    \epsilon_{\mathrm{bg},\mu}=\Gamma_\mu^{(0)}
    \left|\frac{\partial}{\partial\omega}\ln g_\mu(\omega)\right|_{\omega=\omega_{\mathrm D,\mu}}.
    \label{eq:Background_Variation_Parameter_SM}
\end{equation}
A constant-$q_{\mathrm F}$ approximation is justified when the background is weakly varying over both the linewidth and the pole displacement.

Uniform non-radiative broadening $\gamma_{\rm nr}$ adds $-i\gamma_{\rm nr}\mathbb I/2$ to the effective Hamiltonian, so the resolvent is evaluated at $z=\omega+i\gamma_{\rm nr}/2$. At the original reflection zero $\omega=\omega_{\mathrm D,\mu}$, Eq.~\eqref{eq:SM_exact_fano_ratio} gives the normalized zero contrast (relative to the background with the same broadening)
\begin{align}
    \mathcal C_\mu&\equiv1-\left|\frac{r(\omega_{\mathrm D,\mu};\gamma_{\rm nr})}
    {r_{\mathrm{bg},\mu}(\omega_{\mathrm D,\mu};\gamma_{\rm nr})}\right|^2\nonumber\\
    &=1-\left|1+\frac{2i|V_\mu|^2}{\gamma_{\rm nr}}
    g_\mu(\omega_{\mathrm D,\mu}+i\gamma_{\rm nr}/2)\right|^{-2}.
    \label{eq:SM_Fano_Contrast}
\end{align}
The zero is recovered as $\gamma_{\rm nr}\to0^+$ for an isolated coupled diffractive pole with a finite nonzero background.

\section{Coherent Interactions in Circular Polarization Basis}
\label{sm:circular}
For $|\mathbf Q|>\mathrm{k}_0$, Eq.~\eqref{eq:Homogeneous_Shifts} and Eq.~\eqref{eq:SM_projected_collective} gives $\bar{\boldsymbol\Delta}\propto \bar{\boldsymbol\Delta}^{\mathrm H}=\Delta_\parallel^{\mathrm H}\mathbf e_\parallel\mathbf e_\parallel^{\mathsf T}+\Delta_\perp^{\mathrm H}\mathbf e_\perp\mathbf e_\perp^{\mathsf T}$. With $\mathbf e_\parallel=(\cos\theta_{\mathrm Q}, \sin\theta_{\mathrm Q})^{\mathsf T}$, $\mathbf e_\perp=(-\sin\theta_{\mathrm Q}, \cos\theta_{\mathrm Q})^{\mathsf T}$, and $\mathbf e_\sigma=(\mathbf e_x+i\sigma\mathbf e_y)/\sqrt{2}$, we obtain
\begin{equation}
    \mathbf e_\sigma^\dagger
    \bar{\boldsymbol\Delta}^{\mathrm H}
    \mathbf e_{\sigma'}
    =
    \frac{\Delta_\parallel^{\mathrm H}
    +\sigma\sigma'\Delta_\perp^{\mathrm H}}{2}
    e^{i(\sigma'-\sigma)\theta_{\mathrm Q}}.
\end{equation}
The coherent interaction thus takes the matrix form in the circular polarization basis $(\mathbf e_+, \mathbf e_-)$,
\begin{equation}
    \bar{\boldsymbol\Delta}^{\mathrm H}(\mathbf Q)
    =\frac{1}{2}
    \begin{pmatrix}
        \Delta_\parallel^{\mathrm H}+\Delta_\perp^{\mathrm H}
        &
        (\Delta_\parallel^{\mathrm H}-\Delta_\perp^{\mathrm H})
        e^{-2i\theta_{\mathrm Q}}
        \\
        (\Delta_\parallel^{\mathrm H}-\Delta_\perp^{\mathrm H})
        e^{2i\theta_{\mathrm Q}}
        &
        \Delta_\parallel^{\mathrm H}+\Delta_\perp^{\mathrm H}
    \end{pmatrix}.
\end{equation}
As established in the main text the diagonals preserve circular polarization, and cross-polarization coupling comes from the off-diagonals. This polarization structure persists even in the limit of $|\mathbf{Q}| \gg \mathrm{k}_0$, where $\Delta_\parallel^{\mathrm H} \gg \Delta_\perp^{\mathrm H}$, hence the associated angular dependence remains unaltered.

\section{Local Electromagnetic Response and Purcell Enhancement}
\label{sm:purcell}
For an arbitrary incident field at the sheet, expand $\mathbf E_{\rm in}^+(\boldsymbol\rho,0)=\sum_{\mathbf k,\mathbf Q'}e^{i(\mathbf k+\mathbf Q')\cdot\boldsymbol\rho}\mathbf E_{\mathbf Q'}(\mathbf k)$ over the quantization area $A_N=NA_0$. Each Fourier component addresses the same Bloch block for fixed $\mathbf k$, with drive amplitude $\sqrt{N\mathcal F_0 A_0}P_{\nu\mathbf Q'}^*\mathbf E_{\mathbf Q'}/\hbar$. The linear response and Eq.~\eqref{eq:SM_reciprocal_polarization} yield
\begin{align}
    \mathbf P_{\mathbf Q}^{2\rm D}={}&-\frac{\mathcal F_0}{\hbar}
    \sum_{\nu,\nu',\mathbf Q'}P_{\nu\mathbf Q}\bar{\boldsymbol{\mathcal G}}_{\nu\nu'}
    P_{\nu'\mathbf Q'}^*\mathbf E_{\mathbf Q'},\\
    \bar{\mathbf T}_{\mathbf Q\mathbf Q'}={}&-\Gamma_0^{\mathrm H}\mathrm{k}_0
    \sum_{\nu,\nu'}P_{\nu\mathbf Q}\bar{\boldsymbol{\mathcal G}}_{\nu\nu'}P_{\nu'\mathbf Q'}^*,
    \label{eq:SM_General_Tmatrix}
\end{align}
where the in-plane blocks are extended by zero out-of-plane elements when contracted with three-dimensional fields. The scattered field is consequently
\begin{align}
    \mathbf E_{\rm sc}^+(\boldsymbol\rho,z)={}&\sum_{\mathbf k,\mathbf Q,\mathbf Q'}e^{i(\mathbf k+\mathbf Q)\cdot\boldsymbol\rho}
    \bar{\mathbf G}(\mathbf k+\mathbf Q,z;\omega_0)\nonumber\\
    &\times\bar{\mathbf T}_{\mathbf Q\mathbf Q'}\mathbf E_{\mathbf Q'}.
    \label{eq:SM_General_Scattered_Field}
\end{align}
For a dipole $\boldsymbol\wp_e$ at $\mathbf r_e=(\boldsymbol\rho_e,z_e)$, the incident components are
\begin{equation}
    \mathbf E_{\mathbf Q'}(\mathbf k)=\frac{\mathrm{k}_0^2}{\varepsilon_0 A_N}
    e^{-i(\mathbf k+\mathbf Q')\cdot\boldsymbol\rho_e}
    \bar{\mathbf G}(\mathbf k+\mathbf Q',-z_e;\omega_0)\boldsymbol\wp_e.
\end{equation}
Substitution into Eq.~\eqref{eq:SM_General_Scattered_Field}, evaluation at $\mathbf r_e$, and $A_N^{-1}\sum_{\mathbf k}\to\int_{\mathcal K}d^2\mathbf k/(2\pi)^2$ recover the scattered Green tensor in the main text, with the two Green tensors accounting for propagation from the emitter to the sheet and back. In the weak-coupling limit, using $\operatorname{Im}\bar{\mathbf G}_0(\mathbf r_e,\mathbf r_e)=\mathrm{k}_0\mathbb I_3/(6\pi)$ in the spontaneous-emission rate yields $F_P=1+(6\pi/\mathrm{k}_0)\mathbf d_e^\dagger\operatorname{Im}\bar{\mathbf G}_{\rm sc}\mathbf d_e$~\cite{NovotnyHecht2012,WylieSipe1984,Dung2002}.

\end{document}